\documentclass{article}

\usepackage{iclr2027_conference,times}

\usepackage{amsmath}
\usepackage{amssymb}
\usepackage{amsthm}
\usepackage{bm}
\usepackage{booktabs}
\usepackage{float}
\usepackage{placeins}
\usepackage{graphicx}
\usepackage{tikz}
\usetikzlibrary{arrows.meta,calc,patterns,positioning,decorations.pathreplacing}
\usepackage{xcolor}
\usepackage[colorlinks=true,linkcolor=blue,citecolor=blue,urlcolor=blue]{hyperref}
\newcommand{\rev}[1]{#1}
\newenvironment{revblock}{}{}

\newcommand{\R}{\mathbf{R}}

\newcommand{\Ham}{H}
\newcommand{\Hstar}{{H^{\star}}}
\newcommand{\net}{\bm{f}_{\theta}}

\newtheorem{proposition}{Proposition}

\begin{document}

\title{Stepwise Refinement and Label-Free Error Ranking for Kohn--Sham
Hamiltonians}

\author{Mingran Kong, Bartomeu Monserrat \\
Department of Materials Science and Metallurgy \\
University of Cambridge \\
\texttt{\{mk2197,bm418\}@cam.ac.uk}
}
\iclrfinalcopy

\maketitle
\lhead{}

\begin{abstract}
Machine-learned Kohn--Sham Hamiltonians can bypass costly self-consistent density functional theory (DFT) calculations, but their practical use requires identifying predictions with large errors that should be recomputed with DFT. In this work, we introduce HIVE (Hamiltonian Iterative Velocity Estimator), an equivariant Hamiltonian prediction model that also provides an error ranking \rev{that needs no field evaluations beyond the prediction rollout}.
During training, the model sees one randomly sampled point on a deterministic path from zero to the target Hamiltonian. At inference, we repeatedly apply the same field to its evolving Hamiltonian prediction, a process we call the rollout. With this strategy, averaging the stepwise estimates gives the final Hamiltonian, while their dispersion provides a label-free score for ranking likely failures. We test HIVE across four periodic benchmarks with PBE and HSE06 labels, and the results improve the best reported Hamiltonian mean absolute error on three and match it on the fourth. More steps improve accuracy without retraining, mainly because the finer rollout produces better estimates rather than because averaging cancels noise. On newly DFT-labelled structural shifts, the dispersion ranks per-structure error with Spearman correlations of $0.98$–$0.99$ across all three PBE systems. Overall, HIVE provides both an accurate Hamiltonian prediction and a practical uncertainty signal without training a separate model.
\end{abstract}

\section{Introduction}

Kohn--Sham density functional theory (DFT) is the workhorse of electronic
structure calculations for materials and molecules~\citep{hohenberg1964,kohn1965,jones2015}. 
Its computational cost is dominated by the self-consistent cycle, which repeatedly builds and
diagonalizes the Hamiltonian. This cost limits high-throughput
screening and large-scale or long-time simulations.
Equivariant machine-learning models provide a faster alternative by predicting the converged Hamiltonian
$\Hstar(\mathcal S)$ directly from an atomic structure $\mathcal S$ in a localized atomic-orbital basis~\citep{schutt2019schnorb,unke2021phisnet,nigam2022ncenter,deeph_2022,deephe3_2023}. A growing number of 
Hamiltonian prediction methods continuously improve the accuracy on Hamiltonian
prediction benchmarks~\citep{yu2023qhnet,luo2025sphnet,li2025wanet,yu2026qhnetv2,deeph2_2024,hotham_2025,maceh_2025}.

High average accuracy, however, is not sufficient for practical use. A model must also
identify which individual predictions are unreliable and should instead be recomputed with
DFT. This need becomes more important as Hamiltonian models expand towards broad chemical and structural domains~\citep{wang2024universaldeeph,yin2026nextham},
where an error-ranking score could guide selection of structures for DFT verification or active learning~\citep{dpgen2020}. One option is an ensemble of
independently trained models, whose disagreement provides an error
estimate~\citep{deepensembles2017}, but this approach multiplies both training and inference costs.

In this work, we introduce HIVE (Hamiltonian Iterative Velocity Estimator), a shared-weight equivariant model that repeatedly estimates the same target Hamiltonian. HIVE is trained along a deterministic straight path from zero to the normalized target Hamiltonian. For each training example, it samples one path coordinate and predicts the constant target associated with that path, requiring only one field evaluation and no unrolled trajectory. At inference, the same field is evaluated $K$ times while updating an intermediate Hamiltonian, and each evaluation produces a separate estimate of the same normalized target. Their mean yields the final Hamiltonian prediction, and their dispersion $D_M$ measures how consistently the model predicts that target along its own rollout.

This construction gives HIVE both a refinement mechanism and an intrinsic error-ranking score. Increasing the number of steps can improve the prediction without changing the model weights, while $D_M$ requires no field evaluations beyond those already used to produce that prediction. It is important to note that the error-ranking score is interpreted as a ranking signal rather than a calibrated error estimate, so that a large value indicates inconsistent step estimates, but a small value cannot exclude an error shared by every step.

HIVE is related to flow matching strategies through its use of a straight path, but its purpose and construction differ from generative flow models. QHFlow, for example, learns a conditional distribution from a stochastic source~\citep{qhflow2025}, whereas HIVE begins from a fixed zero state and targets a deterministic Hamiltonian, making the outputs at different steps directly comparable. HIVE also differs from iterative Hamiltonian predictors based on self-consistency, whether self-consistency is used as a training signal~\citep{zhang2024selfconsistency} or as a fixed-point iteration~\citep{deqh2024,hamevo2026}. In HIVE, every step estimates the same target, enabling one rollout to produce both the prediction and its error-ranking score. \rev{The contribution is therefore both a principle and a model: a shared-weight rollout whose mean is the prediction and whose dispersion ranks its errors, and an instance of it that is accurate on standard benchmarks; the principle also applies to another backbone (Appendix~\ref{app:review-deephe3}).}

Our contributions are:
\begin{itemize}
\setlength{\itemsep}{2pt}
\item \textbf{A shared-weight prediction and ranking method.} HIVE combines repeated estimates from one equivariant field: their mean produces the Hamiltonian, and their dispersion ranks predictions for DFT verification without an additional model or additional field evaluations.
\item \textbf{A characterization of stepwise refinement.} We derive exact decompositions that separate disagreement among the step estimates from error shared across them. These results clarify what $D_M$ can observe and distinguish improvement from better intermediate estimates from improvement due to averaging.
\item \textbf{State-of-the-art accuracy and structural-shift benchmarks.} On four periodic benchmarks with PBE and HSE06 labels, HIVE improves the strongest reported Hamiltonian MAE on three and matches it on the fourth. Additional inference steps improve accuracy without retraining, primarily because the estimates along the finer rollout become more accurate rather than because averaging removes their disagreement. On newly DFT-labelled structural shifts, $D_M$ ranks per-structure prediction error with Spearman correlations of $0.98$–$0.99$ across all three PBE systems and five displacement levels spanning approximately three decades of error.
\end{itemize}

\section{Stepwise Refinement and Consistency}

\subsection{Hamiltonian target and deterministic path}
\label{sec:masked-state-space}

For an atomic structure $\mathcal{S}$, the prediction target is its converged Kohn--Sham Hamiltonian $\Hstar(\mathcal S)$. In a localized atomic-orbital basis, the Hamiltonian consists of real-space blocks $H^\star_{ij}(\R)$, whose matrix elements 
\begin{equation}
[H^\star_{ij}(\R)]_{\mu\nu}
=\langle\phi_{i\mu}|\hat H_{\mathcal S}|\phi_{j\nu,\R}\rangle
\label{eq:Hblock}
\end{equation}
couple orbital $\mu$ on atom $i$ to orbital $\nu$ on the image of atom $j$ displaced by
$\R$. The on-site block $H^\star_{ii}(\bm 0)$ couples orbitals on one atom and 
all other blocks couple orbitals between atoms.

These Hamiltonian blocks obey the physical symmetries of the atomic-orbital representation: they transform equivariantly under rotations, remain unchanged under rigid translations, reorder under atom permutations, and satisfy the Hermiticity relation $\Ham_{ji}(-\R)=\Ham_{ij}(\R)^{\!\top}$. Representation conventions and implementation details are given in Appendix~\ref{app:H-representation-symmetry}.

To obtain several comparable estimates from one model, we define a deterministic straight path from zero to the normalized target, similar to the straight conditional paths of flow matching~\citep{lipman2023flow} but starting from a fixed zero state rather than a noise distribution:
\begin{equation}
Q(\mathcal S)=\frac{\Hstar(\mathcal S)}{\sigma_H},
\qquad
\widetilde H_t=tQ(\mathcal S),
\qquad
\frac{\mathrm d\widetilde H_t}{\mathrm dt}=Q(\mathcal S),
\label{eq:normalized-target}
\end{equation}
where $\sigma_H$ is a fixed normalization scale estimated from the training set and then frozen. The coordinate $t\in[0,1]$ specifies position along the path and it is not physical time. The intermediate Hamiltonian $\widetilde H_t$ changes with $t$, but its derivative is the same normalized target velocity $Q(\mathcal S)$ everywhere along the path.

We train a field $\net(H,t;\mathcal S)$ to estimate $Q(\mathcal S)$ from the atomic structure, the current Hamiltonian iterate, and the path coordinate. Because every point on the path has the same target, field outputs obtained at different coordinates can be directly averaged and compared.

To accommodate species with different numbers of orbitals, we pad the Hamiltonian blocks and introduce a binary mask $M$, where $M_a=1$ for physical entries and $M_a=0$ for padding. The normalized target satisfies $Q=Q\odot M$, and training and evaluation use the normalized masked norm
\begin{equation}
\|x\|_M^2=\frac{1}{\|M\|_1}\sum_a M_a x_a^2 .
\label{eq:masked-norm}
\end{equation}

\subsection{Single-evaluation training and shared-weight rollout}
\label{sec:degenerate}

For each training example, we sample $t\sim\mathcal U(0,1)$, construct the corresponding teacher iterate $tQ(\mathcal S)$, and minimize
\begin{equation}
\mathcal L(\theta)=\mathbb E_{\mathcal S,\,t\sim\mathcal U(0,1)}
\bigl\|\net(tQ(\mathcal S),t;\mathcal S)-Q(\mathcal S)\bigr\|_M^2.
\label{eq:linear}
\end{equation}
With this strategy, training requires one field evaluation per sampled structure and path coordinate. The teacher iterate is available analytically, so the trajectory need not be simulated or differentiated through.

At inference, we instead evaluate the field on its own evolving iterates. Starting from zero, $K$ uniform Euler steps with $t_k=k/K$ give
\begin{equation}
\widetilde\Ham^{(k+1)}=
\left[
\widetilde\Ham^{(k)}+\frac{1}{K}
\net\!\left(\widetilde\Ham^{(k)},t_k;\mathcal{S}\right)
\right]\odot M,
\qquad \widetilde\Ham^{(0)}=0,
\label{eq:euler}
\end{equation}
The final prediction in physical units is
\begin{equation}
    \widehat\Ham=\sigma_H\widetilde\Ham^{(K)}.
\end{equation}
The same parameters are reused at every step, so the inference step count can be changed without retraining. Each field evaluation produces another estimate of the same target $Q(\mathcal S)$, rather than a different residual or step-specific target. Consequently, the final normalized iterate is the average of the step estimates. Section~\ref{sec:indicator} below uses this observation to define the prediction and its stepwise-consistency score.

We note that the teacher path also admits the formal relation $Q(\mathcal S)=\widetilde\Ham_t/t$ for $t>0$, which raises the possibility of an iterate-only rescaling shortcut. Such a shortcut becomes singular near $t=0$, where the iterate contains vanishing information about the target Hamiltonian and a bounded field must rely on the structure. Appendix~\ref{app:structure-swap} gives the corresponding argument and a swap probe confirming that the trained field remains strongly structure-dependent.

\subsection{Prediction by averaging and stepwise consistency}
\label{sec:indicator}

Let $q_k$ denote the normalized-target estimate produced at step $k$, and let $\overline q$ be the mean of the $K$ estimates:
\begin{equation}
q_k=\net\!\left(\widetilde\Ham^{(k)},t_k;\mathcal S\right),
\qquad
\overline q=\frac{1}{K}\sum_{k=0}^{K-1}q_k,
\qquad k=0,\ldots,K-1.
\label{eq:step-velocity}
\end{equation}
Because every $q_k$ estimates the same target $Q(\mathcal S)$, their disagreement can be measured directly, and we therefore define the masked root-mean-square dispersion
\begin{equation}
D_M^2
=\frac{1}{K}\sum_{k=0}^{K-1}
\|q_k-\overline q\|_M^2.
\label{eq:rms-dispersion}
\end{equation}
The mean $\overline q$ determines the final Hamiltonian prediction, while the dispersion $D_M$ measures the consistency of the estimates produced along the rollout. Figure~\ref{fig:schematic} illustrates this geometry.

\tikzset{
  schem/.style={font=\scriptsize, line cap=round, line join=round},
  ray/.style={-{Stealth[length=4pt]}, thick},
  vel/.style={-{Stealth[length=3.5pt]}, semithick},
  velf/.style={-{Stealth[length=2.4pt]}, line width=0.32pt},
  ptlabel/.style={circle, fill=black, inner sep=0pt, minimum size=3pt},
  ptdata/.style={circle, fill=blue!70!black, inner sep=0pt, minimum size=3.2pt},
  lbl/.style={font=\scriptsize, inner sep=1pt},
  lblt/.style={font=\tiny, inner sep=0.5pt},
}
\newcommand{\schemPanelA}{\begin{tikzpicture}[schem]
  \fill[gray!25] plot[smooth cycle, tension=0.8]
    coordinates {(0.05,0.2) (0.3,0.55) (0.15,0.95) (-0.25,1.1) (-0.55,0.8) (-0.5,0.35)};
  \foreach \p in {(-0.35,0.5),(-0.15,0.85),(0.05,0.4),(-0.3,0.95),(0.1,0.7),(-0.45,0.7),(-0.05,0.55)}
    \fill[gray!70] \p circle (0.6pt);
  \node[lbl] at (-0.15,1.35) {noise $p_0$};
\node[ptlabel] (x0a) at (-0.10,0.95) {};
  \node[ptlabel] (x0b) at (-0.10,0.30) {};
  \node[ptdata] (x1a) at (1.95,0.30) {};
  \node[ptdata] (x1b) at (1.95,0.95) {};
  \node[lbl, right=0.5pt of x1a] {$x_1$};
  \node[lbl, right=0.5pt of x1b] {$x_1'$};
  \node[lbl, left=0.5pt of x0a] {$x_0$};
  \node[lbl, left=0.5pt of x0b] {$x_0'$};
  \draw[thick, blue!60!black] (x0a) -- (x1a);
  \draw[thick, blue!60!black] (x0b) -- (x1b);
  \coordinate (c) at (intersection of x0a--x1a and x0b--x1b);
  \fill[red!70!black] (c) circle (1.3pt);
  \draw[vel, blue!60!black, dashed] (c) -- ($(c)!0.5!(x1a)$);
  \draw[vel, blue!60!black, dashed] (c) -- ($(c)!0.5!(x1b)$);
  \draw[ray, red!70!black] (c) -- ++(0.8,0);
  \node[lbl, text=red!70!black, anchor=west] at ($(c)+(0.85,0)$) {$\mathbb E[v\mid x_t]$};
\end{tikzpicture}}
\newcommand{\schemPanelB}{\begin{tikzpicture}[schem]
  \node[ptlabel] (o) at (0,0) {};
  \foreach \a in {0, 32, 64, 96, 128}
    \draw[ray] (o) -- (\a:1.48) node[ptdata] {};
  \node[lbl, anchor=west] at (0:1.53) {$Q(\mathcal S)$};
  \node[lbl, anchor=south west] at (32:1.5) {$Q(\mathcal S')$};
  \node[lbl, anchor=south] at (64:1.53) {$Q(\mathcal S'')$};
  \node[lbl, anchor=south east] at (128:1.5) {$\cdots$};
  \node[lblt, blue!60!black, anchor=north] at (0.95,-0.05) {$\dot{\widetilde H}_t=Q(\mathcal S)$};
  \draw[gray!60, dashed] (-4:1.48) arc (-4:136:1.48);
  \node[lblt, gray!70!black] at (144:1.33) {$t=1$};
\end{tikzpicture}}
\newcommand{\schemPanelC}{\begin{tikzpicture}[schem]
  \shade[ball color=gray!15, opacity=0.9] (0,0) circle (1.05);
  \draw[gray!60] (0,0) circle (1.05);
  \draw[gray!60] (-1.05,0) arc (180:360:1.05 and 0.32);
  \draw[gray!60, dashed] (1.05,0) arc (0:180:1.05 and 0.32);
\draw[gray!50, thin, dashed] (0,0) -- (146:1.05);
  \draw[gray!50, thin, dashed] (0,0) -- (213:1.05);
  \draw[gray!50, thin, dashed] (0,0) -- (33:1.05);
  \draw[gray!50, thin, dashed] (0,0) -- (-31:1.05);
\foreach \a in {152,161,170,179,188,197,206}
    \foreach \r in {0.24,0.48,0.72}
      \draw[velf, blue!60!black] (\a:\r) -- (\a:{\r+0.125});
\foreach \a in {-25,-16,-7,2,11,20,29}
    \foreach \r in {0.24,0.48,0.72} {
      \pgfmathsetmacro{\dev}{54*sin(17*\a+510*\r)}
      \draw[velf, red!70!black] (\a:\r) -- ++({\a+\dev}:0.125);
    }
\fill[blue!30, opacity=0.82, draw=blue!60!black, thick]
    plot[smooth cycle, tension=0.75]
    coordinates {(150:1.028) (161:1.046) (173:1.038) (185:1.047) (197:1.032) (209:1.018)
                 (206:0.755) (194:0.845) (182:0.782) (169:0.862) (155:0.800)};
  \fill[white, draw=blue!60!black, thin, dashed, rotate around={72:(165:0.945)}] (165:0.945) ellipse (0.052 and 0.03);
  \fill[white, draw=blue!60!black, thin, dashed, rotate around={100:(198:0.935)}] (198:0.935) ellipse (0.046 and 0.027);
\fill[pattern=north east lines, pattern color=red!70!black, draw=red!70!black, thick]
    plot[smooth cycle, tension=0.75]
    coordinates {(29:1.030) (18:1.047) (6:1.036) (-6:1.046) (-18:1.030) (-27:1.016)
                 (-24:0.792) (-12:0.858) (0:0.788) (12:0.850) (25:0.782)};
  \fill[black] (0,0) circle (1.1pt);
  \node[lbl, text=blue!60!black, align=center] at (-0.78,-1.32) {sampled\\(training)};
  \node[lbl, text=red!70!black, align=center] at (0.78,-1.32) {unsampled\\(OOD)};
  \node[lbl] at (0,1.3) {structure space};
\end{tikzpicture}}
\newcommand{\schemPanelD}{\begin{tikzpicture}[schem]
  \coordinate (o) at (0,0);
  \coordinate (q) at (3.05,0.8);    \coordinate (p) at (2.7,1.75);    \coordinate (ou) at ($(o)+(-0.06,0.092)$);
  \coordinate (ol) at ($(o)+(0.06,-0.092)$);
  \coordinate (pu) at ($(p)+(-0.06,0.092)$);
  \coordinate (pl) at ($(p)+(0.06,-0.092)$);
  \fill[red!60!black, opacity=0.12] (ou) -- (pu) -- (pl) -- (ol) -- cycle;
  \draw[red!60!black, opacity=0.45, thin] (ou) -- (pu);
  \draw[red!60!black, opacity=0.45, thin] (ol) -- (pl);
  \draw[{Bar}-{Bar}, red!60!black, thin] ($(ou)!0.65!(pu)$) -- ($(ol)!0.65!(pl)$);
  \node[lbl, red!60!black, anchor=south] at ($(ou)!0.65!(pu)+(0.05,0.1)$) {$D_M$};
\draw[thick] (o) -- (q);
  \draw[thick, dashed] (o) -- (p);
\coordinate (s0) at (o);
  \coordinate (s1) at (0.42,0.36);
  \coordinate (s2) at (0.95,0.50);
  \coordinate (s3) at (1.35,0.98);
  \coordinate (s4) at (1.82,1.08);
  \coordinate (s5) at (2.25,1.55);
  \coordinate (s6) at (p);
\coordinate (g1) at ($(s0)+2*($(s1)-(s0)$)$);
  \coordinate (g2) at ($(g1)+(0.7,0.95)$);
  \coordinate (g3) at ($(g2)+2*($(s6)-(s5)$)$);
  \draw[vel, gray!55] (s0) -- (g1);
  \draw[vel, gray!55] (g1) -- (g2);
  \draw[vel, gray!55] (g2) -- (g3);
  \fill[gray!55] (g3) circle (1.4pt);
  \draw[ray, gray!75] ($(g3)+(0.05,-0.06)$) -- ($(p)+(-0.05,0.06)$);
  \node[lbl, gray!75, anchor=east] at ($(g3)+(-0.1,0.0)$) {$K$-reducible};
  \foreach \i/\j in {0/1,1/2,2/3,3/4,4/5,5/6}
    \draw[vel, blue!60!black] (s\i) -- (s\j);
  \node[lbl, blue!60!black, anchor=east] at (0.72,0.9) {$q_k/K$};
\node[ptlabel] at (o) {};
  \node[ptdata] at (q) {};
  \node[lbl, anchor=west] at ($(q)+(0.08,-0.02)$) {$Q$};
  \fill[red!70!black] (p) circle (1.6pt);
  \node[lbl, blue!60!black, anchor=west] at ($(p)+(0.14,0.16)$) {$\widetilde H^{(K)}=\overline q$};
\coordinate (qb) at (2.85,1.5);            \fill[red!60!black, opacity=0.10] (qb) circle (0.2915);
  \draw[red!60!black, opacity=0.5, thin, dashed] (qb) circle (0.2915);
  \fill[red!60!black] (qb) circle (1.1pt);
  \draw[ray, red!70!black] ($(q)+(0.0,0.09)$) -- ($(qb)+(-0.02,-0.08)$);
  \node[lbl, red!70!black, anchor=west] at ($($(q)!0.5!(qb)$)+(0.12,-0.02)$) {$b$ (bias)};
  \draw[red!70!black, thin] (qb) -- ($(qb)+(0.2915,0)$);
  \node[lbl, red!70!black, anchor=west] at ($(qb)+(0.33,0.0)$) {$\sqrt{r\sigma^2}$};
\end{tikzpicture}}
\begin{figure}[t]
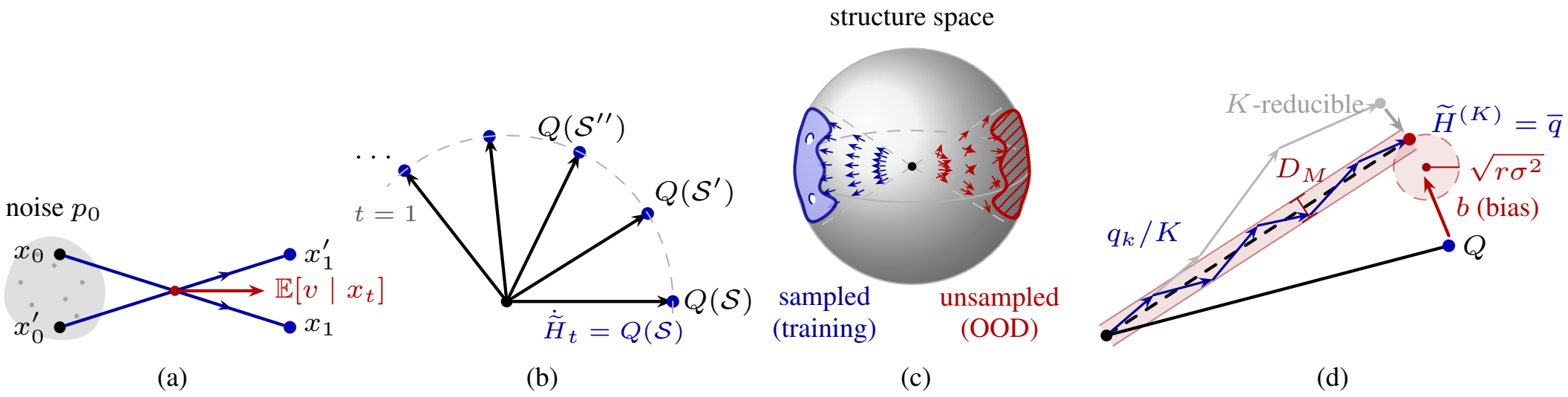

\centering
\begin{minipage}[b]{0.22\textwidth}\centering\schemPanelA\\[-1pt]{\scriptsize (a)}\end{minipage}\hfill
\begin{minipage}[b]{0.245\textwidth}\centering\schemPanelB\\[-1pt]{\scriptsize (b)}\end{minipage}\hfill
\begin{minipage}[b]{0.225\textwidth}\centering\schemPanelC\\[-1pt]{\scriptsize (c)}\end{minipage}\hfill
\begin{minipage}[b]{0.30\textwidth}\centering\schemPanelD\\[-1pt]{\scriptsize (d)}\end{minipage}
\caption{Geometry of the stepwise estimates.
\textbf{(a)} Generative flow matching: conditional paths from noise to data can
meet at the same $(x_t,t)$, where the learned marginal velocity is the
expectation of the conditional ones.
\textbf{(b)} Our setting: every structure leaves the same source
$\widetilde H_0=0$ along a unit-time straight path of constant velocity
$Q(\mathcal S)$, so conditioning on $\mathcal S$ leaves no competing target.
\textbf{(c)} The ball is Hamiltonian space, its centre $\widetilde H_0=0$; one
ray per structure, angle labelling the structure and radius the path coordinate $t$. Sectors
mark the training region (blue), unsampled in-distribution pockets (dashed) and
an unsampled out-of-distribution region (hatched). Short arrows are the learned velocity: radial
inside the training region, so the $K$ estimates agree and averaging helps;
scattered outside it, so the same average exposes their disagreement.
\textbf{(d)} A $K$-step rollout ($K=6$) chains estimates $q_k/K$ and ends at
$\overline q=\widetilde H^{(K)}$; the coarser $K=3$ rollout (gray) is drawn
landing farther from $Q$. $D_M$ is the spread of one sample's
$q_k$; the disc is a population quantity, centred at $Q+b$ with radius
$\sqrt{r\sigma^2}$, the residual that averaging cannot remove
(Proposition~\ref{prop:correlated-temporal-average}).}
\label{fig:schematic}
\end{figure}

\begin{proposition}[Per-structure averaging and error decomposition]
\label{prop:temporal-decomposition}
For any structure $\mathcal{S}$, the uniform Euler rollout in Eq.~\eqref{eq:euler} satisfies
\begin{equation}
\widetilde\Ham^{(K)}=\overline q\odot M,
\label{eq:euler-temporal-average}
\end{equation}
Moreover, the mean squared error of the individual step estimates decomposes exactly as
\begin{equation}
\frac{1}{K}\sum_{k=0}^{K-1}\|q_k-Q\|_M^2
=
D_M^2+\|\widetilde\Ham^{(K)}-Q\|_M^2.
\label{eq:temporal-decomposition}
\end{equation}
The proof is given in Appendix~\ref{app:temporal-decomposition}. Equation~\eqref{eq:euler-temporal-average} follows by unrolling the equal-step Euler updates from zero: the final normalized iterate is the masked mean of the step estimates. Equation~\eqref{eq:temporal-decomposition} is the corresponding bias–variance identity for a fixed structure. It separates the error of the individual estimates into their disagreement, $D_M^2$, and the error that remains after averaging.
\end{proposition}

The identity in Eq.~\eqref{eq:temporal-decomposition} clarifies both the value and the limitation of $D_M$. A large value means that the model gives inconsistent estimates of the same target along its rollout and therefore provides evidence that the prediction is unreliable. A small value, however, does not imply accuracy, as all steps may agree on the same incorrect target. We therefore use $D_M$ as an error-ranking score, not as a calibrated estimate of the prediction error.

A population-level decomposition further explains when averaging improves the final prediction. For a fixed step count $K$, let
\begin{equation}
    \delta_k=q_k-Q
\end{equation}
be the error of step $k$. Let $b=\frac1K\sum_{k}\mathbb E[\delta_k]$ be the step-averaged bias, let $\sigma^2$ be the average squared fluctuation about $b$, and let $r$ be the average pairwise correlation between those fluctuations. The expected terminal error then satisfies

\begin{align}
\mathbb E\|\widetilde\Ham^{(K)}-Q\|_M^2
&=\underbrace{\|b\|_M^2}_{\text{common bias}}
+\underbrace{\frac{1-r}{K}\sigma^2}_{K\text{-reducible component}}
+\underbrace{r\sigma^2}_{\text{cross-step correlation}},
\label{eq:correlated-terminal-error}
\end{align}
while the expected dispersion is
\begin{align}
\mathbb E D_M^2
&=\frac{K-1}{K}
\underbrace{(1-r)\sigma^2}_{\text{non-common stepwise error}}.
\label{eq:correlated-dispersion}
\end{align}
\begin{proposition}[Population error decomposition]
\label{prop:correlated-temporal-average}
At fixed $K$, define $\delta_k$, $b$, $\sigma^2$, and $r$ under the masked
population measure specified in Appendix~\ref{app:correlated-temporal-average}.
Then Eqs.~\eqref{eq:correlated-terminal-error}--\eqref{eq:correlated-dispersion} hold.
\end{proposition}
Equation~\eqref{eq:correlated-terminal-error} separates three contributions to the terminal error. The first is bias shared on average across the steps; the second is the non-common component that averaging can suppress; and the third arises from correlated errors and remains after averaging. Equation~\eqref{eq:correlated-dispersion} shows that $D_M$ measures the non-common component: it is large when the step estimates disagree, but it does not reveal bias or error shared across the rollout.

These equations apply separately at each value of $K$. Increasing $K$ changes both the path coordinates at which the field is evaluated and the intermediate iterates it encounters, so $b$, $\sigma^2$, and $r$ may also change. The decomposition therefore does not imply that a longer rollout must always be more accurate. Instead, it allows us to distinguish improvement caused by averaging from improvement caused by better estimates along the finer rollout.

\begin{figure}[t]
\centering
\includegraphics[width=0.95\textwidth]{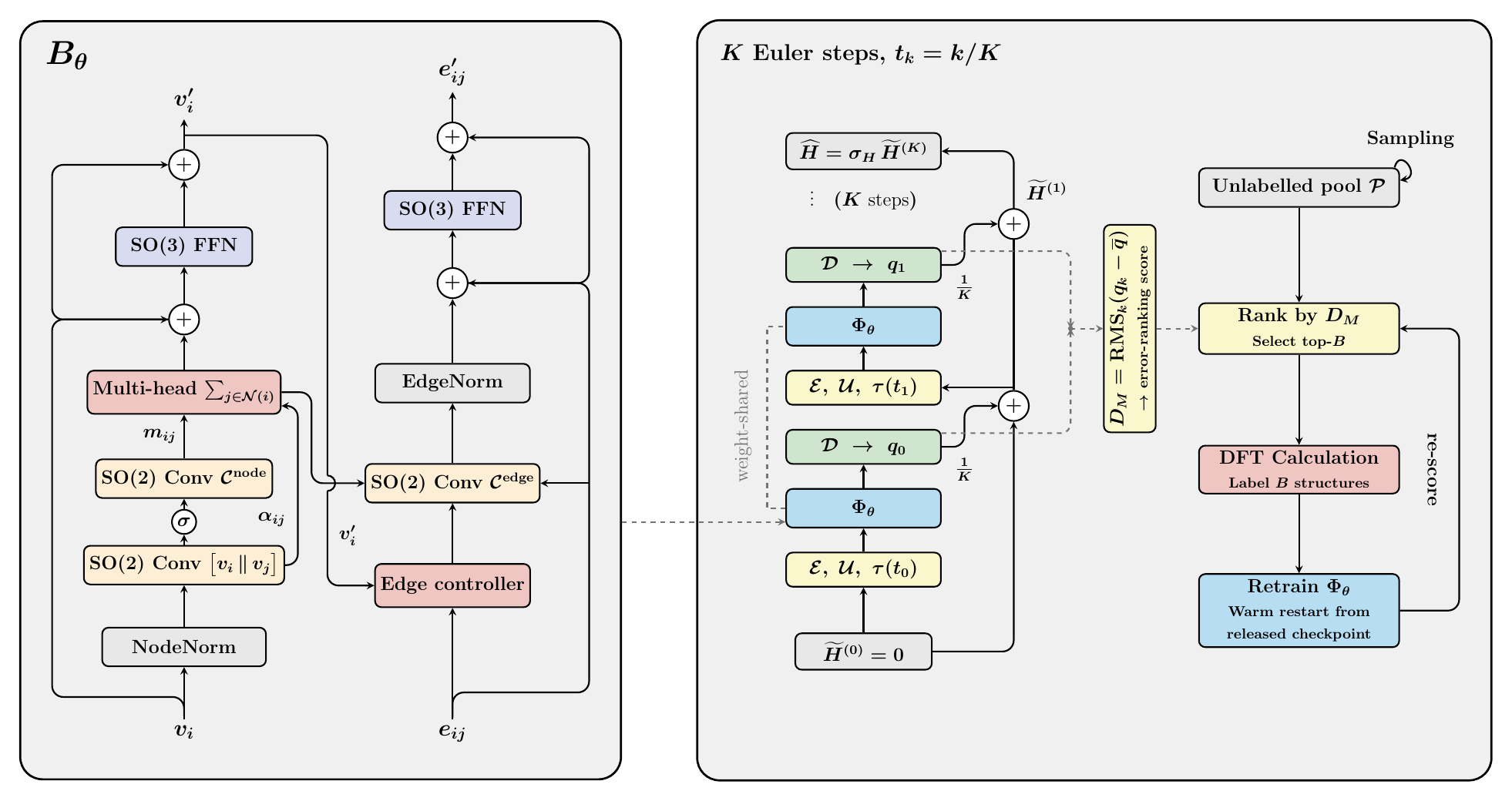}
\caption{One shared vector field produces both the stepwise estimates and
the Hamiltonian prediction. \textbf{Left:} one constituent $SO(3)$-equivariant
interaction block $B_\theta$; one or more such blocks form the interaction
network $\Phi_\theta$.
\textbf{Right:} the complete $\Phi_\theta$ is reused at every integration step;
starting from $\widetilde\Ham^{(0)}=0$, each Euler step decodes
a target estimate $q_k$ and updates the Hamiltonian state. Since every
$q_k$ estimates the same constant target velocity, their masked
dispersion defines the stepwise-consistency score $D_M(\mathcal{S})$ in
Eq.~\eqref{eq:rms-dispersion}; it is a label-free uncertainty score, not a
calibrated estimate of predictive error.}
\label{fig:overview}
\end{figure}

Finally, we note that the score preserves the physical symmetry of the prediction. If the field is rotation equivariant and the mask contains complete angular-momentum multiplets, then $D_M(g\mathcal S)=D_M(\mathcal S)$ for any rotation $g$, with the direct verification in Appendix~\ref{app:temporal-decomposition}. All $q_k$ are already produced during the prediction rollout, so evaluating $D_M$ requires only a reduction over those outputs and no additional field evaluations or independently trained models.

\subsection{Shared equivariant field}
\label{sec:equivariant-field}

The field $\net(\widetilde\Ham_t,t;\mathcal S)$ combines three inputs: the atomic geometry $\mathcal{S}$, the current Hamiltonian iterate $\widetilde\Ham_t$, and the path coordinate $t$. We represent the structure as a graph in which on-site Hamiltonian blocks are associated with nodes and off-site blocks with edges. The geometry supplies the initial node $\bm n^0$ and edge $\bm e^0$ features.

The current Hamiltonian blocks are converted into irreducible $SO(3)$ features through a Clebsch–Gordan encoding $\mathcal E$, followed by learned projections $\mathcal U_{\mathrm n}$ and $\mathcal U_{\mathrm e}$ into the node and edge channels~\citep{deephe3_2023,e3nn}. A sinusoidal embedding followed by an MLP produces the path-coordinate features $\tau(t)$. Because $t$ is a scalar, these features are added only to the $l=0$ channels:
\begin{equation}
\bm n_t=\bm n^0+
\mathcal U_{\mathrm n}\mathcal E
\bigl(\widetilde\Ham_t^{\mathrm{node}}\bigr)
+\tau(t)\bm\delta_{l0},
\qquad
\bm e_t=\bm e^0+
\mathcal U_{\mathrm e}\mathcal E
\bigl(\widetilde\Ham_t^{\mathrm{edge}}\bigr)
+\tau(t)\bm\delta_{l0},
\label{eq:vel_features}
\end{equation}

An equivariant interaction network $\Phi_\theta$ processes these features together with the fixed geometric information $\mathcal G(\mathcal S)$, and a decoder $\mathcal{D}$ maps its output back to Hamiltonian blocks:
\begin{equation}
\net(\widetilde\Ham_t,t;\mathcal{S})
=\mathcal{D}\!\left(
\Phi_\theta(\bm n_t,\bm e_t;\mathcal G(\mathcal S))
\right).
\label{eq:vel}
\end{equation}
The interaction network combines the $SO(2)$ convolution used by eSCN~\citep{escn2023} with the equivariant attention mechanism of EquiformerV2~\citep{equiformerv2}. Reverse off-site blocks are reconstructed by transposition, $H_{ji}(-\mathbf R)=H_{ij}(\mathbf R)^{\!\top}$, which enforces their Hermiticity relation. On-site blocks are predicted directly, and their symmetry is learned. Appendix~\ref{app:training} describes the interaction blocks and the path embedding, while Appendix~\ref{app:H-representation-symmetry} gives the encoder and decoder details.

The entire interaction network is reused with the same parameters at every rollout step. Geometry-dependent features can therefore be cached, while only the Hamiltonian iterate and path coordinate change between evaluations. The network depth controls the capacity of each evaluation, whereas $K$ controls the number of shared-field evaluations performed at inference. Thus, changing $K$ changes the inference budget without introducing new parameters or requiring retraining. Figure~\ref{fig:overview} summarizes this shared-weight computation.

\FloatBarrier
\section{Experiments}
\label{sec:experiments}

We test HIVE with three questions. First, how accurately does it predict Hamiltonians, and how does accuracy change when the same checkpoint is evaluated with more rollout steps? Second, can the label-free dispersion $D_M$ rank prediction errors on both test structures and controlled structural shifts? Third, which part of the rollout accounts for the improvement obtained from additional steps?

\subsection{Predictive accuracy and fixed-weight refinement}
\label{sec:setup}

\label{sec:accuracy}
\label{sec:depth}

We evaluate HIVE on four periodic benchmarks: monolayer graphene, monolayer MoS$_2$, and bilayer graphene with PBE labels~\citep{Perdew1996gga}, and bilayer graphene with HSE06 hybrid-functional labels~\citep{deephhybrid_2024}. Dataset definitions, splits, and baseline sources are given in Appendix~\ref{app:setup}.

Table~\ref{tab:accuracy} compares the test-set Hamiltonian MAE at $K=8$ with previously reported results. HIVE improves the strongest reported value on monolayer MoS$_2$ and on both bilayer graphene benchmarks, while matching the reported precision on monolayer graphene. Specifically, its MAE is approximately half the Hot-Ham value on MoS$_2$ and 22\% lower on bilayer graphene with PBE labels, and compared to DeepH-hybrid it is 25\% lower on bilayer graphene with HSE06 labels.

\begin{table}[!t]
\caption{Test-set accuracy. Hamiltonian MAE (meV) reported in the literature
alongside ours at $K=8$; the full sweep over $K$ is in Table~\ref{tab:k-sweep}
(Appendix~\ref{app:training}). The error decomposition at the same $K$ is in
Table~\ref{tab:decomposition}. The best result in each
column is bold. On monolayer graphene, Hot-Ham reports only two decimals, and
at that precision it equals our $0.0665$, so both are bold.
$^{\ddagger}$Third-party retraining; dashes mark unavailable results. Datasets and
baseline sources are in
Appendix~\ref{app:baseline-provenance}.}
\label{tab:accuracy}
\centering
\small
\setlength{\tabcolsep}{5pt}
\begin{tabular}{lcccc}
\toprule
Method & \shortstack{Monolayer\\Graphene} & \shortstack{Monolayer\\MoS$_2$} & \shortstack{Bilayer\\Graphene (PBE)} & \shortstack{Bilayer\\Graphene (HSE)} \\
\midrule
DeepH         & 2.10 & 1.00 & 1.9$^{\ddagger}$ & -- \\
DeepH-E3      & 0.40 & 0.46 & 0.41$^{\ddagger}$ & -- \\
HamGNN        & 0.35$^{\ddagger}$ & 1.20$^{\ddagger}$ & -- & -- \\
DeePTB        & 0.14 & 0.14 & -- & -- \\
DeepH-2       & 0.12 & 0.21 & 0.17 & -- \\
Hot-Ham       & \textbf{0.07} & 0.12 & 0.15 & -- \\
DeepH-hybrid  & --   & --   & --   & 0.147 \\
\midrule
HIVE (ours), $K=8$ & \textbf{0.0665} & \textbf{0.0626} & \textbf{0.1172} & \textbf{0.1100} \\
\bottomrule
\end{tabular}
\end{table}

These results use one checkpoint per system. To isolate the effect of inference-time computation, we hold the model parameters fixed and vary only the number of Euler steps. Increasing $K$ from one to four reduces the MAE on every benchmark, including a 41.6\% reduction on monolayer MoS$_2$. The largest improvements occur within the first few evaluations. Monolayer graphene, MoS$_2$, and bilayer graphene with HSE06 labels then approach plateaus, whereas bilayer graphene with PBE labels reaches its minimum at an intermediate $K$ and increases slightly afterward. Thus, $K$ provides a test-time accuracy–cost trade-off without retraining, although a longer rollout is not guaranteed to be more accurate. The complete sweep is reported in Table~\ref{tab:k-sweep}. \rev{At the cost of one field evaluation (137\,ms), HIVE with $K=1$ reaches $0.0815$\,meV on monolayer graphene, whereas a direct predictor with the same backbone, trained on the same data, reaches $0.1081$\,meV (Appendix~\ref{app:review-direct}). On one A100, HIVE ($105.9$M parameters) takes $137$\,ms per field evaluation and $922$\,ms for $K=8$, compared with $153$\,ms for DeepH-E3 ($0.72$M) and $47$\,ms for Hot-Ham ($0.95$M); Appendix~\ref{app:review-cost} compares representative backbones of each operation type under identical conditions.}

\subsection{Ranking prediction error under structural shift}
\label{sec:rank}

\label{sec:calibration}

We next test the main practical use of $D_M$: identifying predictions that should be verified with DFT. This requires labels that were not available when the model was trained. To build them, for each PBE benchmark we select eighteen validation structures, apply displacements with amplitudes $\varsigma\in\{0,0.03,0.1,0.3,1\}$\,\AA, and calculate new OpenMX reference Hamiltonians for all ninety resulting structures. We then compare $D_M$ at $K=8$ with the per-structure Hamiltonian MAE of the same prediction. The displacement protocol and DFT settings are given in Appendix~\ref{app:indicator}.

Figure~\ref{fig:dispersion-summary} shows that $D_M$ closely tracks the true error under these controlled shifts. Across the five displacement levels, the error spans approximately three orders of magnitude, while the log–log relation between $D_M$ and MAE has a slope close to one. The Spearman correlations are $0.988$, $0.988$, and $0.981$ for monolayer graphene, MoS$_2$, and bilayer graphene, respectively. Thus, a score computed without reference labels recovers almost the same ordering as the true prediction error in all three systems.

\begin{figure}[t]
\centering
\includegraphics[width=\textwidth]{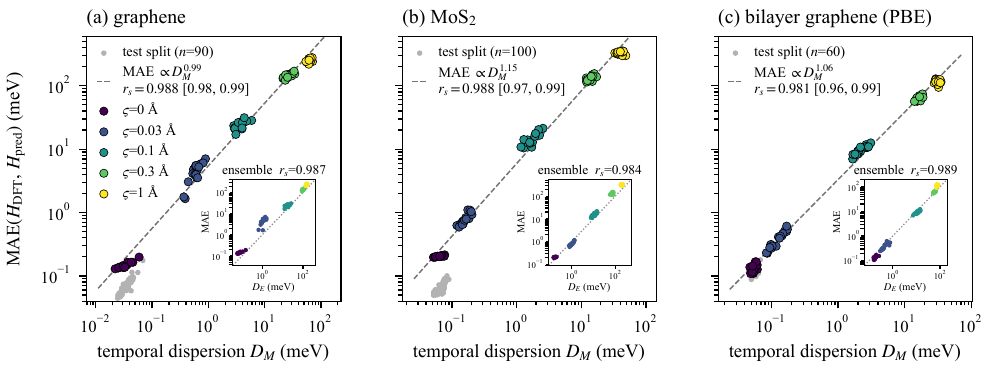}
\caption{Temporal dispersion against true error. For each PBE/OpenMX benchmark,
eighteen validation structures displaced by
$\varsigma\in\{0,0.03,0.1,0.3,1\}$~\AA\ and relabelled with OpenMX: the
label-free score $D_M$ ($K=8$) against the true per-structure MAE of the same
predictions. Grey points are the in-distribution test split at the same $K$;
dashed lines are log--log fits; $r_s$ is the Spearman correlation over the $90$
relabelled structures, with a bootstrap $95\%$ interval over parent structures.
The insets repeat the same comparison for a three-member deep ensemble of
independently trained models, using the cross-member dispersion $D_E$ in place
of $D_M$ and the error of the ensemble mean, so their absolute scale is not
comparable with the main panels. Displacement and relabelling protocol, exact
values and selective-prediction results: Appendix~\ref{app:indicator};
ensemble details: Appendix~\ref{app:ensemble}.}
\label{fig:dispersion-summary}
\end{figure}

The score also contains information within individual displacement levels. Up to $0.3$\,\AA, the ordering produced by $D_M$ largely agrees with the ordering of the true errors, with within-level rank correlations above $0.7$ in most cells (Table~\ref{tab:rmsd-control}). This effect is not explained merely by differences in displacement magnitude: within each level, those magnitudes vary by only about 4\%, and ranking by displacement is usually less effective than ranking by $D_M$. At $1$\,\AA, all predictions have errors comparable to the hopping integrals themselves and are already unusable. In this regime, $D_M$ continues to flag these structures but no longer orders their errors reliably. \rev{This is a milder failure than the overconfidence often reported for ensemble uncertainties of neural-network potentials far from the training data~\citep{kahle2022quality}.}

The newly calculated labels introduce a small offset relative to the released benchmark labels, even for the undisplaced structures. This shifts their measured errors above the original test-set cloud without affecting $D_M$, which never observes either label set. Appendix~\ref{app:indicator} quantifies this offset and reports the complete within-level and selective-prediction results. On the original test splits, where the errors occupy a much narrower range, ranking by $D_M$ recovers 57–94\% of the oracle improvement in area under the risk–coverage curve~\citep{Geifman2017selective}.

Equation~\eqref{eq:temporal-decomposition} explains why $D_M$ should be interpreted as a ranking score rather than an error magnitude. It measures disagreement among the step estimates but cannot observe an error shared by all of them. The fraction of stepwise error visible through $D_M$ varies substantially across systems and structures, so no universal conversion from $D_M$ to MAE exists. Nevertheless, the observable component is sufficient to rank the shifted structures with correlations above $0.98$.

For comparison, we evaluate a deep ensemble of three independently trained models. Its cross-model dispersion gives similar rank correlations ($0.987$, $0.984$, and $0.989$; Fig.~\ref{fig:dispersion-summary}, insets), but requires three \rev{separately} trained models\rev{, roughly three times the training of one HIVE model,} and twenty-four field evaluations for an eight-step prediction. HIVE uses one model and obtains $D_M$ from the eight evaluations already used for its prediction. Because the ensemble was not matched to HIVE under a common compute budget, this comparison concerns error-ranking ability rather than attainable predictive accuracy; further details are given in Appendix~\ref{app:ensemble}. \rev{At matched inference cost (the same three models with two steps each, $0.8\times$ the latency of one model at $K=8$), the ensemble is more accurate than the average single model on all three PBE systems and ranks test-split errors better on MoS$_2$ and bilayer graphene, with similar ranking on monolayer graphene; on the displaced structures both reach pooled $r_s$ of $0.98$--$0.99$. The ensemble requires three trained models, whereas HIVE obtains its ranking from one.}

\subsection{Why additional steps improve accuracy}
\label{sec:steps-accuracy}

Having established that the rollout improves prediction and provides a useful ranking score, we finally ask where the accuracy gain from a larger $K$ comes from. The population decomposition in Eqs.~\eqref{eq:correlated-terminal-error} and \eqref{eq:correlated-dispersion} distinguishes two mechanisms. First, averaging can suppress the non-common component on which the step estimates disagree. Second, changing $K$ changes the path coordinates and intermediate iterates seen by the field, and can therefore change the bias $b$, fluctuation scale $\sigma^2$, and correlation $r$ of the estimates themselves.

\begin{figure}[!htb]
\centering
\includegraphics[width=\textwidth]{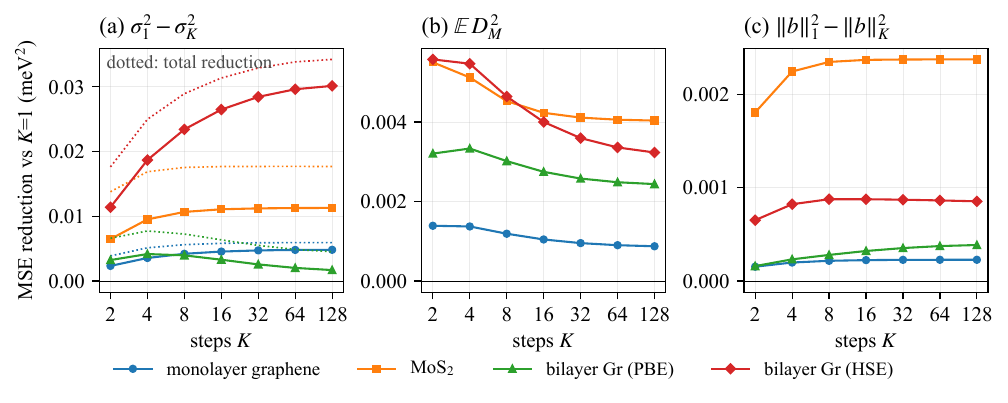}
\caption{Where the gain from additional steps comes from. For each system
the reduction of the test-set terminal MSE relative to $K=1$ is decomposed
exactly, by
Eqs.~\eqref{eq:correlated-terminal-error}--\eqref{eq:correlated-dispersion},
into three parts, one per panel: \textbf{(a)} the part due to a smaller
stepwise variance, $\sigma^2_1-\sigma^2_K$ (dotted lines: the total
reduction); \textbf{(b)} the part removed by averaging over steps,
$(1-r)\sigma^2_K(1-1/K)$; \textbf{(c)} the part due to a smaller common bias,
$\|b\|^2_1-\|b\|^2_K$. The three sum to the total reduction. Quantities are
the bias-corrected estimates of Appendix~\ref{app:correlated-temporal-average},
whose sampling correction preserves the decomposition identity exactly.}
\label{fig:decompK}
\end{figure}

Figure~\ref{fig:decompK} decomposes the reduction in terminal MSE relative to $K=1$ into three terms: the reduction in $\sigma^2$, the component removed by averaging, and the reduction in $\lVert b\rVert_M^2$. These contributions sum exactly to the total reduction at each $K$. These results indicate that averaging is helpful but is never the dominant source of improvement. On monolayer graphene, it accounts for 36\% of the gain at $K=2$ and 21\% at $K=8$, with similar behavior on the other systems. By $K=8$, the component that further averaging could remove is at most 6.3\% of the terminal MSE across the four benchmarks (Table~\ref{tab:decomposition}). Most of the improvement instead comes from lower stepwise fluctuation and, to a lesser extent, lower common bias. In other words, a finer rollout improves accuracy mainly because the field produces better estimates along the altered sequence of iterates, not simply because more estimates are averaged.

This analysis concerns the error of the field outputs, rather than the distance between each intermediate Hamiltonian and the final target. A reduction in $\sigma^2$ is therefore consistent with, but does not by itself prove, that the finer rollout supplies more informative intermediate iterates.

Behavior beyond $K=8$ is system dependent. MoS$_2$ saturates by approximately $K=16$, bilayer graphene with HSE06 labels continues to improve slowly, and bilayer graphene with PBE labels becomes marginally worse as $\sigma^2$ increases. One possible explanation is that a long rollout drifts away from the teacher iterates encountered during training, although we have not measured this directly. These results show that additional steps are a useful refinement mechanism, but continued improvement will ultimately require a better field rather than an indefinitely longer rollout.

\begin{table}[!htb]
\caption{Decomposition of the test-set terminal MSE at $K=8$ into its sources,
following Proposition~\ref{prop:correlated-temporal-average}. Components are
percentages of the terminal MSE; $r$ is the average pairwise correlation of the
step errors. Estimation details are in Appendix~\ref{app:correlated-temporal-average}.}
\label{tab:decomposition}
\centering
\small
\setlength{\tabcolsep}{5pt}
\begin{tabular}{lcccc}
\toprule
 & \shortstack{Monolayer\\Graphene} & \shortstack{Monolayer\\MoS$_2$} & \shortstack{Bilayer\\Graphene (PBE)} & \shortstack{Bilayer\\Graphene (HSE)} \\
\midrule
Terminal MSE (meV$^2$)       & 0.0357 & 0.0103 & 0.1250 & 0.0603 \\
Common bias (\%)             & 1.18 & 4.22 & 0.92 & 1.84 \\
$K$-reducible component (\%) & 0.48 & 6.25 & 0.34 & 1.10 \\
Cross-step correlation (\%)  & 98.35 & 89.53 & 98.74 & 97.06 \\
Average correlation $r$      & 0.963 & 0.642 & 0.973 & 0.917 \\
\bottomrule
\end{tabular}
\end{table}

\section{Discussion and limitations}
\label{sec:conclusion}

HIVE turns an iterative Hamiltonian predictor into a sequence of comparable estimates of one target. Reusing the same equivariant field provides two benefits: averaging the estimates produces an accurate Hamiltonian, while their disagreement provides a label-free score for ranking likely failures. The refinement analysis shows that most of the accuracy gain from additional steps comes from better estimates along the finer rollout, rather than from averaging alone. The benefit therefore saturates after relatively few steps and is not guaranteed to be monotonic. Increasing $K$ offers a useful test-time accuracy–cost trade-off, but it cannot substitute indefinitely for improving the underlying field.

The interpretation of $D_M$ is deliberately limited. It measures disagreement among the step estimates and cannot detect an error shared by all of them. A large $D_M$ provides evidence that a prediction is unreliable, whereas a small value does not certify accuracy. Its scale also varies across systems and types of shift, so it should be used to rank structures rather than as a calibrated prediction of MAE. Any operational threshold for accepting a prediction or triggering a DFT calculation would require labelled calibration for the intended domain.

Our empirical evidence has a correspondingly defined scope. We evaluate error ranking under isotropic displacements in three PBE/OpenMX datasets, using one model trained on each mature dataset. These experiments do not establish performance under broader changes in composition, bonding, phase, or electronic-structure method. They also do not test the early stages of active learning, where a model trained on a small and scattered set of configurations may not yet produce a smooth field. Evaluating $D_M$ in these settings, and determining how its ranking quality evolves as training data are acquired, are important directions for future work. \rev{Our active-learning pilot (Appendix~\ref{app:selection}) uses only $100$ candidates at one amplitude, too few to show an advantage over random selection, which uncertainty-based acquisition often fails to beat on in-distribution error~\citep{munjal2022robust,luth2023navigating,karamcheti2021mind}. Like DeepH, DeepH-E3, and Hot-Ham, we train and test on one system at a time; cross-system benchmarks are left for future work. HIVE still needs DFT labels: it replaces the self-consistent step near the training data, and $D_M$ flags structures to return to DFT (Appendix~\ref{app:review-dft}).}

The same principle may extend beyond HIVE to other iterative predictors, provided that their intermediate outputs are comparable estimates of a common target. Under that condition, stepwise consistency can supply a failure-ranking signal from computations already required for prediction. HIVE demonstrates this principle for Kohn–Sham Hamiltonians, combining competitive accuracy with an intrinsic mechanism for prioritizing structures for DFT verification.

\section*{AI Use Statement}
AI assistance was used for code debugging, mathematical derivations, and
grammatical refinement. All AI-assisted derivations were independently verified
by the authors.

\bibliographystyle{plainnat}
\bibliography{refs_rev}

\begin{thebibliography}{44}
\providecommand{\natexlab}[1]{#1}
\providecommand{\url}[1]{\texttt{#1}}
\expandafter\ifx\csname urlstyle\endcsname\relax
  \providecommand{\doi}[1]{doi: #1}\else
  \providecommand{\doi}{doi: \begingroup \urlstyle{rm}\Url}\fi

\bibitem[Geifman and El-Yaniv(2017)]{Geifman2017selective}
Yonatan Geifman and Ran El-Yaniv.
\newblock Selective classification for deep neural networks.
\newblock In I.~Guyon, U.~Von Luxburg, S.~Bengio, H.~Wallach, R.~Fergus,
  S.~Vishwanathan, and R.~Garnett, editors, \emph{Advances in Neural
  Information Processing Systems}, volume~30. Curran Associates, Inc., 2017.
\newblock URL
  \url{https://proceedings.neurips.cc/paper_files/paper/2017/file/4a8423d5e91fda00bb7e46540e2b0cf1-Paper.pdf}.

\bibitem[Geiger and Smidt(2022)]{e3nn}
Mario Geiger and Tess Smidt.
\newblock {e3nn: Euclidean Neural Networks}, 2022.
\newblock URL \url{https://arxiv.org/abs/2207.09453}.

\bibitem[Gong et~al.(2023)Gong, Li, Zou, Xu, Duan, and Xu]{deephe3_2023}
Xiaoxun Gong, He~Li, Nianlong Zou, Runzhang Xu, Wenhui Duan, and Yong Xu.
\newblock General framework for e(3)-equivariant neural network representation
  of density functional theory hamiltonian.
\newblock \emph{Nature Communications}, 14\penalty0 (1):\penalty0 2848, May
  2023.
\newblock ISSN 2041-1723.
\newblock \doi{10.1038/s41467-023-38468-8}.
\newblock URL \url{https://doi.org/10.1038/s41467-023-38468-8}.

\bibitem[Hafner et~al.(2006)Hafner, Wolverton, and Ceder]{hafner2006toward}
J{\"u}rgen Hafner, Christopher Wolverton, and Gerbrand Ceder.
\newblock Toward computational materials design: The impact of density
  functional theory on materials research.
\newblock \emph{MRS Bulletin}, 31\penalty0 (9):\penalty0 659--668, 2006.
\newblock \doi{10.1557/mrs2006.174}.

\bibitem[Hohenberg and Kohn(1964)]{hohenberg1964}
P.~Hohenberg and W.~Kohn.
\newblock Inhomogeneous electron gas.
\newblock \emph{Phys. Rev.}, 136:\penalty0 B864--B871, Nov 1964.
\newblock \doi{10.1103/PhysRev.136.B864}.
\newblock URL \url{https://link.aps.org/doi/10.1103/PhysRev.136.B864}.

\bibitem[Jiao et~al.(2023)Jiao, Huang, Lin, Han, Chen, Lu, and Liu]{cspnet}
Rui Jiao, Wenbing Huang, Peijia Lin, Jiaqi Han, Pin Chen, Yutong Lu, and Yang
  Liu.
\newblock Crystal structure prediction by joint equivariant diffusion.
\newblock In \emph{Thirty-seventh Conference on Neural Information Processing
  Systems}, 2023.
\newblock URL \url{https://openreview.net/forum?id=DNdN26m2Jk}.

\bibitem[Jones(2015)]{jones2015}
R.~O. Jones.
\newblock Density functional theory: Its origins, rise to prominence, and
  future.
\newblock \emph{Rev. Mod. Phys.}, 87:\penalty0 897--923, Aug 2015.
\newblock \doi{10.1103/RevModPhys.87.897}.
\newblock URL \url{https://link.aps.org/doi/10.1103/RevModPhys.87.897}.

\bibitem[Kahle and Zipoli(2022)]{kahle2022quality}
Leonid Kahle and Federico Zipoli.
\newblock Quality of uncertainty estimates from neural network potential
  ensembles.
\newblock \emph{Phys. Rev. E}, 105\penalty0 (1):\penalty0 015311, 2022.
\newblock \doi{10.1103/PhysRevE.105.015311}.

\bibitem[Karamcheti et~al.(2021)Karamcheti, Krishna, Fei-Fei, and
  Manning]{karamcheti2021mind}
Siddharth Karamcheti, Ranjay Krishna, Li~Fei-Fei, and Christopher~D. Manning.
\newblock Mind your outliers! {I}nvestigating the negative impact of outliers
  on active learning for visual question answering.
\newblock In \emph{Proceedings of the 59th Annual Meeting of the Association
  for Computational Linguistics and the 11th International Joint Conference on
  Natural Language Processing (ACL-IJCNLP)}, 2021.
\newblock arXiv:2107.02331.

\bibitem[Kim et~al.(2024)Kim, Yoo, Kim, Cha, Kim, and
  Hong]{kim2024simulationfree}
Semin Kim, Jaehoon Yoo, Jinwoo Kim, Yeonwoo Cha, Saehoon Kim, and Seunghoon
  Hong.
\newblock Simulation-free training of neural {ODE}s on paired data.
\newblock In \emph{The Thirty-eighth Annual Conference on Neural Information
  Processing Systems}, 2024.
\newblock URL \url{https://openreview.net/forum?id=GOgKhunkfw}.

\bibitem[Kim et~al.(2025)Kim, Kim, Kim, and Ahn]{qhflow2025}
Seongsu Kim, Nayoung Kim, Dongwoo Kim, and Sungsoo Ahn.
\newblock High-order equivariant flow matching for density functional theory
  hamiltonian prediction.
\newblock In \emph{The Thirty-ninth Annual Conference on Neural Information
  Processing Systems}, 2025.
\newblock URL \url{https://openreview.net/forum?id=iFIjNXb0Y5}.

\bibitem[Kohn and Sham(1965)]{kohn1965}
W.~Kohn and L.~J. Sham.
\newblock Self-consistent equations including exchange and correlation effects.
\newblock \emph{Phys. Rev.}, 140:\penalty0 A1133--A1138, Nov 1965.
\newblock \doi{10.1103/PhysRev.140.A1133}.
\newblock URL \url{https://link.aps.org/doi/10.1103/PhysRev.140.A1133}.

\bibitem[Lakshminarayanan et~al.(2017)Lakshminarayanan, Pritzel, and
  Blundell]{deepensembles2017}
Balaji Lakshminarayanan, Alexander Pritzel, and Charles Blundell.
\newblock Simple and scalable predictive uncertainty estimation using deep
  ensembles.
\newblock In I.~Guyon, U.~Von Luxburg, S.~Bengio, H.~Wallach, R.~Fergus,
  S.~Vishwanathan, and R.~Garnett, editors, \emph{Advances in Neural
  Information Processing Systems}, volume~30. Curran Associates, Inc., 2017.
\newblock URL
  \url{https://proceedings.neurips.cc/paper_files/paper/2017/file/9ef2ed4b7fd2c810847ffa5fa85bce38-Paper.pdf}.

\bibitem[Li et~al.(2022)Li, Wang, Zou, Ye, Xu, Gong, Duan, and Xu]{deeph_2022}
He~Li, Zun Wang, Nianlong Zou, Meng Ye, Runzhang Xu, Xiaoxun Gong, Wenhui Duan,
  and Yong Xu.
\newblock Deep-learning density functional theory hamiltonian for efficient ab
  initio electronic-structure calculation.
\newblock \emph{Nature Computational Science}, 2\penalty0 (6):\penalty0
  367--377, Jun 2022.
\newblock ISSN 2662-8457.
\newblock \doi{10.1038/s43588-022-00265-6}.
\newblock URL \url{https://doi.org/10.1038/s43588-022-00265-6}.

\bibitem[Li et~al.(2016)Li, Liu, Chen, Lin, Ren, Lin, Yang, and
  He]{Pengfei2016abacus}
Pengfei Li, Xiaohui Liu, Mohan Chen, Peize Lin, Xinguo Ren, Lin Lin, Chao Yang,
  and Lixin He.
\newblock Large-scale ab initio simulations based on systematically improvable
  atomic basis.
\newblock \emph{Computational Materials Science}, 112:\penalty0 503--517, 2016.
\newblock ISSN 0927-0256.
\newblock \doi{https://doi.org/10.1016/j.commatsci.2015.07.004}.
\newblock URL
  \url{https://www.sciencedirect.com/science/article/pii/S0927025615004140}.

\bibitem[Li et~al.(2025)Li, Xia, Huang, Wei, Harshe, Yang, Luo, Wang, Zhang,
  Liu, Shao, and Gerstein]{li2025wanet}
Yunyang Li, Zaishuo Xia, Lin Huang, Xinran Wei, Samuel Harshe, Han Yang, Erpai
  Luo, Zun Wang, Jia Zhang, Chang Liu, Bin Shao, and Mark Gerstein.
\newblock {Enhancing the Scalability and Applicability of Kohn-Sham
  Hamiltonians for Molecular Systems}.
\newblock In Y.~Yue, A.~Garg, N.~Peng, F.~Sha, and R.~Yu, editors,
  \emph{International Conference on Learning Representations}, volume 2025,
  pages 918--962, 2025.
\newblock URL
  \url{https://proceedings.iclr.cc/paper_files/paper/2025/file/035a73893121b4534bb3314e831050b1-Paper-Conference.pdf}.

\bibitem[Liang et~al.(2026)Liang, Wang, Ding, Wang, Wang, Xing, and
  Sun]{hotham_2025}
Zhixin Liang, Yunlong Wang, Chi Ding, Junjie Wang, Hui-Tian Wang, Dingyu Xing,
  and Jian Sun.
\newblock Hot-ham: an accurate and efficient e(3)-equivariant machine-learning
  electronic structures calculation framework.
\newblock \emph{Chinese Physics Letters}, 43\penalty0 (2):\penalty0 020704, jan
  2026.
\newblock \doi{10.1088/0256-307X/43/2/020704}.
\newblock URL \url{https://doi.org/10.1088/0256-307X/43/2/020704}.

\bibitem[Liao et~al.(2024)Liao, Wood, Das, and Smidt]{equiformerv2}
Yi-Lun Liao, Brandon Wood, Abhishek Das, and Tess Smidt.
\newblock Equiformerv2: Improved equivariant transformer for scaling to
  higher-degree representations.
\newblock In B.~Kim, Y.~Yue, S.~Chaudhuri, K.~Fragkiadaki, M.~Khan, and Y.~Sun,
  editors, \emph{International Conference on Learning Representations}, volume
  2024, pages 39282--39309, 2024.
\newblock URL
  \url{https://proceedings.iclr.cc/paper_files/paper/2024/file/ab12e8f3443c1a789f595b18d8c597b4-Paper-Conference.pdf}.

\bibitem[Lipman et~al.(2023)Lipman, Chen, Ben-Hamu, Nickel, and
  Le]{lipman2023flow}
Yaron Lipman, Ricky T.~Q. Chen, Heli Ben-Hamu, Maximilian Nickel, and Matt Le.
\newblock {Flow Matching for Generative Modeling}, 2023.
\newblock URL \url{https://arxiv.org/abs/2210.02747}.

\bibitem[Loshchilov and Hutter(2019)]{loshchilov2018adamw}
Ilya Loshchilov and Frank Hutter.
\newblock Decoupled weight decay regularization.
\newblock In \emph{International Conference on Learning Representations}, 2019.
\newblock URL \url{https://openreview.net/forum?id=Bkg6RiCqY7}.

\bibitem[Lou et~al.(2026)Lou, Yue, Wei, Deng, and Zhu]{hamevo2026}
Yunhong Lou, Xihang Yue, Xinran Wei, Tianqi Deng, and Linchao Zhu.
\newblock {A Fixed-Point Neural Operator for Size- and Functional-Transferable
  Hamiltonian Prediction}, 2026.
\newblock URL \url{https://arxiv.org/abs/2606.14498}.

\bibitem[Luo et~al.(2025)Luo, Wei, Huang, Li, Yang, Xia, Wang, Liu, Shao, and
  Zhang]{luo2025sphnet}
Erpai Luo, Xinran Wei, Lin Huang, Yunyang Li, Han Yang, Zaishuo Xia, Zun Wang,
  Chang Liu, Bin Shao, and Jia Zhang.
\newblock {Efficient and Scalable Density Functional Theory {H}amiltonian
  Prediction through Adaptive Sparsity}.
\newblock In Aarti Singh, Maryam Fazel, Daniel Hsu, Simon Lacoste-Julien, Felix
  Berkenkamp, Tegan Maharaj, Kiri Wagstaff, and Jerry Zhu, editors,
  \emph{Proceedings of the 42nd International Conference on Machine Learning},
  volume 267 of \emph{Proceedings of Machine Learning Research}, pages
  41368--41390. PMLR, 13--19 Jul 2025.
\newblock URL \url{https://proceedings.mlr.press/v267/luo25l.html}.

\bibitem[L{\"u}th et~al.(2023)L{\"u}th, Bungert, Klein, and
  Jaeger]{luth2023navigating}
Carsten~T. L{\"u}th, Till~J. Bungert, Lukas Klein, and Paul~F. Jaeger.
\newblock Navigating the pitfalls of active learning evaluation: A systematic
  framework for meaningful performance assessment.
\newblock In \emph{Advances in Neural Information Processing Systems
  (NeurIPS)}, 2023.
\newblock arXiv:2301.10625.

\bibitem[Munjal et~al.(2022)Munjal, Hayat, Hayat, Sourati, and
  Khan]{munjal2022robust}
Prateek Munjal, Nasir Hayat, Munawar Hayat, Jamshid Sourati, and Shadab Khan.
\newblock Towards robust and reproducible active learning using neural
  networks.
\newblock In \emph{Proceedings of the IEEE/CVF Conference on Computer Vision
  and Pattern Recognition (CVPR)}, 2022.
\newblock arXiv:2002.09564.

\bibitem[Nigam et~al.(2022)Nigam, Willatt, and Ceriotti]{nigam2022ncenter}
Jigyasa Nigam, Michael~J. Willatt, and Michele Ceriotti.
\newblock Equivariant representations for molecular hamiltonians and n-center
  atomic-scale properties.
\newblock \emph{The Journal of Chemical Physics}, 156\penalty0 (1):\penalty0
  014115, 01 2022.
\newblock ISSN 0021-9606.
\newblock \doi{10.1063/5.0072784}.
\newblock URL \url{https://doi.org/10.1063/5.0072784}.

\bibitem[Ozaki(2003)]{Ozaki2003openmx}
T.~Ozaki.
\newblock Variationally optimized atomic orbitals for large-scale electronic
  structures.
\newblock \emph{Phys. Rev. B}, 67:\penalty0 155108, Apr 2003.
\newblock \doi{10.1103/PhysRevB.67.155108}.
\newblock URL \url{https://link.aps.org/doi/10.1103/PhysRevB.67.155108}.

\bibitem[Passaro and Zitnick(2023)]{escn2023}
Saro Passaro and C.~Lawrence Zitnick.
\newblock Reducing {SO}(3) convolutions to {SO}(2) for efficient equivariant
  {GNN}s.
\newblock In Andreas Krause, Emma Brunskill, Kyunghyun Cho, Barbara Engelhardt,
  Sivan Sabato, and Jonathan Scarlett, editors, \emph{Proceedings of the 40th
  International Conference on Machine Learning}, volume 202 of
  \emph{Proceedings of Machine Learning Research}, pages 27420--27438. PMLR,
  23--29 Jul 2023.
\newblock URL \url{https://proceedings.mlr.press/v202/passaro23a.html}.

\bibitem[Perdew et~al.(1996)Perdew, Burke, and Ernzerhof]{Perdew1996gga}
John~P. Perdew, Kieron Burke, and Matthias Ernzerhof.
\newblock Generalized gradient approximation made simple.
\newblock \emph{Phys. Rev. Lett.}, 77:\penalty0 3865--3868, Oct 1996.
\newblock \doi{10.1103/PhysRevLett.77.3865}.
\newblock URL \url{https://link.aps.org/doi/10.1103/PhysRevLett.77.3865}.

\bibitem[Qian et~al.(2026)Qian, Vitartas, Kermode, and Maurer]{maceh_2025}
Chen Qian, Valdas Vitartas, James~R. Kermode, and Reinhard~J. Maurer.
\newblock Equivariant electronic hamiltonian prediction with many-body message
  passing.
\newblock \emph{npj Computational Materials}, 12\penalty0 (1):\penalty0 169,
  Mar 2026.
\newblock ISSN 2057-3960.
\newblock \doi{10.1038/s41524-026-02020-1}.
\newblock URL \url{https://doi.org/10.1038/s41524-026-02020-1}.

\bibitem[Sch{\"u}tt et~al.(2019)Sch{\"u}tt, Gastegger, Tkatchenko, M{\"u}ller,
  and Maurer]{schutt2019schnorb}
K.~T. Sch{\"u}tt, M.~Gastegger, A.~Tkatchenko, K.-R. M{\"u}ller, and R.~J.
  Maurer.
\newblock Unifying machine learning and quantum chemistry with a deep neural
  network for molecular wavefunctions.
\newblock \emph{Nature Communications}, 10\penalty0 (1):\penalty0 5024, Nov
  2019.
\newblock ISSN 2041-1723.
\newblock \doi{10.1038/s41467-019-12875-2}.
\newblock URL \url{https://doi.org/10.1038/s41467-019-12875-2}.

\bibitem[Tang et~al.(2024)Tang, Li, Lin, Gong, Jin, He, Jiang, Ren, Duan, and
  Xu]{deephhybrid_2024}
Zechen Tang, He~Li, Peize Lin, Xiaoxun Gong, Gan Jin, Lixin He, Hong Jiang,
  Xinguo Ren, Wenhui Duan, and Yong Xu.
\newblock A deep equivariant neural network approach for efficient hybrid
  density functional calculations.
\newblock \emph{Nature Communications}, 15\penalty0 (1):\penalty0 8815, Oct
  2024.
\newblock ISSN 2041-1723.
\newblock \doi{10.1038/s41467-024-53028-4}.
\newblock URL \url{https://doi.org/10.1038/s41467-024-53028-4}.

\bibitem[{The Nobel Foundation}(1998)]{nobel1998chemistry}
{The Nobel Foundation}.
\newblock The {N}obel {P}rize in {C}hemistry 1998: {W}alter {K}ohn and {J}ohn
  {A}. {P}ople.
\newblock \url{https://www.nobelprize.org/prizes/chemistry/1998/summary/},
  1998.

\bibitem[Unke et~al.(2021)Unke, Bogojeski, Gastegger, Geiger, Smidt, and
  M\"{u}ller]{unke2021phisnet}
Oliver Unke, Mihail Bogojeski, Michael Gastegger, Mario Geiger, Tess Smidt, and
  Klaus-Robert M\"{u}ller.
\newblock Se(3)-equivariant prediction of molecular wavefunctions and
  electronic densities.
\newblock In M.~Ranzato, A.~Beygelzimer, Y.~Dauphin, P.S. Liang, and J.~Wortman
  Vaughan, editors, \emph{Advances in Neural Information Processing Systems},
  volume~34, pages 14434--14447. Curran Associates, Inc., 2021.
\newblock URL
  \url{https://proceedings.neurips.cc/paper_files/paper/2021/file/78f1893678afbeaa90b1fa01b9cfb860-Paper.pdf}.

\bibitem[Van~Noorden et~al.(2014)Van~Noorden, Maher, and
  Nuzzo]{vannoorden2014top100}
Richard Van~Noorden, Brendan Maher, and Regina Nuzzo.
\newblock The top 100 papers.
\newblock \emph{Nature}, 514\penalty0 (7524):\penalty0 550--553, 2014.
\newblock \doi{10.1038/514550a}.

\bibitem[Wang et~al.(2024{\natexlab{a}})Wang, Li, Tang, Tao, Wang, Yuan, Chen,
  Duan, and Xu]{deeph2_2024}
Yuxiang Wang, He~Li, Zechen Tang, Honggeng Tao, Yanzhen Wang, Zilong Yuan,
  Zezhou Chen, Wenhui Duan, and Yong Xu.
\newblock Deeph-2: Enhancing deep-learning electronic structure via an
  equivariant local-coordinate transformer, 2024{\natexlab{a}}.
\newblock URL \url{https://arxiv.org/abs/2401.17015}.

\bibitem[Wang et~al.(2024{\natexlab{b}})Wang, Li, Tang, Li, Yuan, Tao, Zou,
  Bao, Liang, Chen, Xu, Bian, Xu, Wang, Si, Duan, and
  Xu]{wang2024universaldeeph}
Yuxiang Wang, Yang Li, Zechen Tang, He~Li, Zilong Yuan, Honggeng Tao, Nianlong
  Zou, Ting Bao, Xinghao Liang, Zezhou Chen, Shanghua Xu, Ce~Bian, Zhiming Xu,
  Chong Wang, Chen Si, Wenhui Duan, and Yong Xu.
\newblock {Universal materials model of deep-learning density functional theory
  Hamiltonian}.
\newblock \emph{Science Bulletin}, 69\penalty0 (16):\penalty0 2514--2521,
  August 2024{\natexlab{b}}.
\newblock ISSN 2095-9273.
\newblock \doi{10.1016/j.scib.2024.06.011}.
\newblock URL \url{http://dx.doi.org/10.1016/j.scib.2024.06.011}.

\bibitem[Wang et~al.(2024{\natexlab{c}})Wang, Liu, Zou, Zhang, Wei, Huang, Wu,
  and Shao]{deqh2024}
Zun Wang, Chang Liu, Nianlong Zou, He~Zhang, Xinran Wei, Lin Huang, Lijun Wu,
  and Bin Shao.
\newblock Infusing self-consistency into density functional theory hamiltonian
  prediction via deep equilibrium models.
\newblock In \emph{The Thirty-eighth Annual Conference on Neural Information
  Processing Systems}, 2024{\natexlab{c}}.
\newblock URL \url{https://openreview.net/forum?id=PSVkinBs4u}.

\bibitem[Wood et~al.(2025)Wood, Dzamba, Fu, Gao, Shuaibi, Barroso-Luque,
  Abdelmaqsoud, Gharakhanyan, Kitchin, Levine, Michel, Sriram, Cohen, Das,
  Sahoo, Rizvi, Ulissi, and Zitnick]{uma}
Brandon~M Wood, Misko Dzamba, Xiang Fu, Meng Gao, Muhammed Shuaibi, Luis
  Barroso-Luque, Kareem Abdelmaqsoud, Vahe Gharakhanyan, John~R. Kitchin,
  Daniel~S. Levine, Kyle Michel, Anuroop Sriram, Taco Cohen, Abhishek Das,
  Sushree~Jagriti Sahoo, Ammar Rizvi, Zachary~Ward Ulissi, and C.~Lawrence
  Zitnick.
\newblock {UMA}: A family of universal models for atoms.
\newblock In \emph{The Thirty-ninth Annual Conference on Neural Information
  Processing Systems}, 2025.
\newblock URL \url{https://openreview.net/forum?id=SvopaNxYWt}.

\bibitem[Yin et~al.(2026)Yin, Dai, Pan, and He]{yin2026nextham}
Shi Yin, Zujian Dai, Xinyang Pan, and Lixin He.
\newblock {Advancing Universal Deep Learning for Electronic-Structure
  Hamiltonian Prediction of Materials}, 2026.
\newblock URL \url{https://arxiv.org/abs/2509.19877}.

\bibitem[Yu et~al.(2023)Yu, Xu, Qian, Qian, and Ji]{yu2023qhnet}
Haiyang Yu, Zhao Xu, Xiaofeng Qian, Xiaoning Qian, and Shuiwang Ji.
\newblock {Efficient and Equivariant Graph Networks for Predicting Quantum
  {H}amiltonian}.
\newblock In Andreas Krause, Emma Brunskill, Kyunghyun Cho, Barbara Engelhardt,
  Sivan Sabato, and Jonathan Scarlett, editors, \emph{Proceedings of the 40th
  International Conference on Machine Learning}, volume 202 of
  \emph{Proceedings of Machine Learning Research}, pages 40412--40424. PMLR,
  23--29 Jul 2023.
\newblock URL \url{https://proceedings.mlr.press/v202/yu23i.html}.

\bibitem[Yu et~al.(2026)Yu, Lin, Zhang, Qian, and Ji]{yu2026qhnetv2}
Haiyang Yu, Yuchao Lin, Xuan Zhang, Xiaofeng Qian, and Shuiwang Ji.
\newblock {Efficient Prediction of SO(3)-Equivariant Hamiltonian Matrices via
  SO(2) Local Frames}, 2026.
\newblock URL \url{https://arxiv.org/abs/2506.09398}.

\bibitem[Zhang et~al.(2024)Zhang, Liu, Wang, Wei, Liu, Zheng, Shao, and
  Liu]{zhang2024selfconsistency}
He~Zhang, Chang Liu, Zun Wang, Xinran Wei, Siyuan Liu, Nanning Zheng, Bin Shao,
  and Tie-Yan Liu.
\newblock Self-consistency training for density-functional-theory {H}amiltonian
  prediction.
\newblock In Ruslan Salakhutdinov, Zico Kolter, Katherine Heller, Adrian
  Weller, Nuria Oliver, Jonathan Scarlett, and Felix Berkenkamp, editors,
  \emph{Proceedings of the 41st International Conference on Machine Learning},
  volume 235 of \emph{Proceedings of Machine Learning Research}, pages
  59329--59357. PMLR, 21--27 Jul 2024.
\newblock URL \url{https://proceedings.mlr.press/v235/zhang24ak.html}.

\bibitem[Zhang et~al.(2020)Zhang, Wang, Chen, Zeng, Zhang, Wang, and
  E]{dpgen2020}
Yuzhi Zhang, Haidi Wang, Weijie Chen, Jinzhe Zeng, Linfeng Zhang, Han Wang, and
  Weinan E.
\newblock Dp-gen: A concurrent learning platform for the generation of reliable
  deep learning based potential energy models.
\newblock \emph{Computer Physics Communications}, 253:\penalty0 107206, 2020.
\newblock ISSN 0010-4655.
\newblock \doi{https://doi.org/10.1016/j.cpc.2020.107206}.
\newblock URL
  \url{https://www.sciencedirect.com/science/article/pii/S001046552030045X}.

\bibitem[Zhouyin et~al.(2025)Zhouyin, Gan, Pandey, Zhang, and Gu]{slem_2024}
Zhanghao Zhouyin, Zixi Gan, Shishir~Kumar Pandey, Linfeng Zhang, and Qiangqiang
  Gu.
\newblock Learning local equivariant representations for quantum operators.
\newblock In \emph{The Thirteenth International Conference on Learning
  Representations}, 2025.
\newblock URL \url{https://openreview.net/forum?id=kpq3IIjUD3}.

\end{thebibliography}

\appendix
\section{Mathematical results}

This appendix proves the step-averaging identities introduced in Sec.~\ref{sec:indicator}, establishes their behavior under rotations, and describes the finite-sample correction used in the empirical decomposition.

\subsection{Per-structure averaging and rotation invariance}
\label{app:temporal-decomposition}

\begin{proof}[Proof of Proposition~\ref{prop:temporal-decomposition}]
Recall that
\begin{equation}
q_k(\mathcal{S})=\net\!\left(\widetilde\Ham^{(k)},t_k;\mathcal S\right),
\qquad
\overline q(\mathcal{S})=\frac{1}{K}\sum_{k=0}^{K-1}q_k(\mathcal{S}).
\end{equation}
Because the rollout starts from $\widetilde\Ham^{(0)}=0$ and the update in Eq.~\eqref{eq:euler} is masked at every step, induction gives
\begin{equation}
    \widetilde\Ham^{(k)}=\widetilde\Ham^{(k)}\odot M \qquad \text{for all }k.
\end{equation}
Unrolling the $K$ uniform Euler steps therefore yields
\begin{equation}
\widetilde\Ham^{(K)}
=\frac{1}{K}\sum_{k=0}^{K-1}q_k\odot M
=\overline q\odot M,
\end{equation}
which proves Eq.~\eqref{eq:euler-temporal-average}.

To obtain the error decomposition, write $q_k-Q=(q_k-\overline q)+(\overline q-Q)$. Averaging the squared masked norm over the rollout gives
\begin{equation}
\frac{1}{K}\sum_{k=0}^{K-1}\|q_k-Q\|_M^2
=D_M^2+\|\overline q-Q\|_M^2,
\end{equation}
where the cross-term vanishes because
\begin{equation}
    \frac{1}{K}\sum_k\langle q_k-\overline q,\overline q-Q\rangle_M=\left\langle\frac{1}{K}\sum_k(q_k-\overline q),\overline q-Q\right\rangle_M=0.
\end{equation}
Since the masked norm ignores padded coordinates, $\|x\odot M\|_M=\|x\|_M$ for binary $M$. Together with $Q=Q\odot M$ and Eq.~\eqref{eq:euler-temporal-average}, this gives
\begin{equation}
\|\overline q-Q\|_M^2
=\|\overline q\odot M-Q\|_M^2
=\|\widetilde\Ham^{(K)}-Q\|_M^2,
\label{eq:euler-terminal-error}
\end{equation}
which proves Eq.~\eqref{eq:temporal-decomposition}. Thus, the average stepwise error separates exactly into the terminal prediction error and the disagreement among the step estimates. This identity holds for each structure and does not require a probabilistic assumption about the step errors.
\end{proof}

\paragraph{Rotation invariance.}
Let $\mathcal T_g$ denote the blockwise action of a rotation $g$ on the Hamiltonian representation of Eq.~\eqref{eq:equivariance}. Assume that the learned vector field is equivariant, $\net(\mathcal{T}_g\widetilde\Ham,t;g\cdot\mathcal S)=\mathcal T_g \net(\widetilde\Ham,t;\mathcal S)$, and that the mask contains complete angular-momentum multiplets, so that masking commutes with $\mathcal T_g$. Induction from $\widetilde H^{(0)}=0$ using Eq.~\eqref{eq:euler} gives
\begin{equation}
\widetilde\Ham^{(k)}(g\mathcal S)
=\mathcal T_g\widetilde\Ham^{(k)}(\mathcal S).
\end{equation}
It follows that
\begin{equation}
    q_k(g\mathcal S)=\mathcal T_gq_k(\mathcal S).
\end{equation}
Consequently $\overline q(g\mathcal S)=\mathcal T_g\overline q(\mathcal S)$. Because $\mathcal T_g$ is an isometry of the masked inner product, preservation of the masked norm in every summand of Eq.~\eqref{eq:rms-dispersion} proves
\begin{equation}
    D_M(g\mathcal S)=D_M(\mathcal S).
\end{equation}
The target transforms in the same way, $Q(g\mathcal S)=\mathcal T_gQ(\mathcal S)$, because $Q=\Hstar/\sigma_H$ and $\Hstar$ obeys Eq.~\eqref{eq:equivariance}. Hence, by the equivariance of the rollout shown above and the isometry of $\mathcal T_g$,
\begin{equation}
    \bigl\|\widetilde\Ham^{(K)}(g\mathcal S)-Q(g\mathcal S)\bigr\|_M
    =\bigl\|\mathcal T_g\bigl(\widetilde\Ham^{(K)}(\mathcal S)-Q(\mathcal S)\bigr)\bigr\|_M
    =\bigl\|\widetilde\Ham^{(K)}(\mathcal S)-Q(\mathcal S)\bigr\|_M,
\end{equation}
and the same argument applied to each $\|q_k-Q\|_M$ shows that every term of Eq.~\eqref{eq:temporal-decomposition} is independent of the coordinate frame.

\subsection{Population decomposition and finite-sample estimation}
\label{app:correlated-temporal-average}

\begin{proof}[Proof of Proposition~\ref{prop:correlated-temporal-average}]
\emph{Pooled population measure.} Structures may carry different orbital masks, so we pool coordinate occurrences rather than weighting structures equally. Let $M_{\mathcal S}$ be the mask of structure $\mathcal S$ and $p_a=\Pr(M_{\mathcal S,a}=1)$. For fields $x,y$ supported on valid coordinates, define
\begin{equation}
    \mathbb E\langle x,y\rangle_M
    :=\frac{\mathbb E\bigl[\sum_a M_{\mathcal S,a}\,x_a y_a\bigr]}{\mathbb E\,\|M_{\mathcal S}\|_1},
    \qquad
    \mathbb E\|x\|_M^2:=\mathbb E\langle x,x\rangle_M ,
\end{equation}
which weights every valid coordinate occurrence equally and reduces to the structure average of Eq.~\eqref{eq:masked-norm} when all structures share one mask. For a deterministic field $c$, $\|c\|_M^2:=\sum_a p_a c_a^2/\sum_a p_a$. All expectations of masked norms and inner products in this subsection, including those in Proposition~\ref{prop:correlated-temporal-average}, are taken in this sense; the finite-sample estimators below are its empirical counterpart.

Let $\delta_k=q_k-Q$ be the error of step $k$, and define the step-averaged error by $\delta=\tfrac{1}{K}\sum_{k=0}^{K-1}\delta_k$. On valid coordinates,
$\delta=\widetilde H^{(K)}-Q$. We define the step-averaged population bias coordinate-wise, conditionally on the coordinate being present,
\begin{equation}
    b_a=\frac1K\sum_{k=0}^{K-1}\mathbb E[\delta_{k,a}\mid M_{\mathcal S,a}=1]=\mathbb E[\delta_a\mid M_{\mathcal S,a}=1],
\end{equation}
and introduce errors relative to the step-averaged bias
\begin{equation}
    \xi_k=\delta_k-b, \qquad \xi=\frac{1}{K}\sum_{k=0}^{K-1}\xi_k.
\end{equation}
Although the individual $\xi_k$ need not have zero mean, their average satisfies $\mathbb E[\xi_a\mid M_{\mathcal S,a}=1]=0$ for every $a$, and hence $\mathbb E\langle c,\xi\rangle_M=0$ for any deterministic field $c$.

Let
\begin{equation}
    \sigma^2=\frac1K\sum_{k=0}^{K-1}\mathbb E\|\xi_k\|_M^2
\end{equation}
denote the average centered step error. For $\sigma^2>0$, define the mean pairwise correlation by
\begin{equation}
    r=\frac{1}{K(K-1)\sigma^2}\sum_{k\neq l}\mathbb E\langle\xi_k,\xi_l\rangle_M.
\end{equation}
Because $\delta=b+\xi$ and $\mathbb E\langle b,\xi\rangle_M=0$,
\begin{align}
    \mathbb E\|\widetilde\Ham^{(K)}-Q\|_M^2=\mathbb E\|\delta\|_M^2
    =\|b\|_M^2+\mathbb E\|\xi\|_M^2.
\end{align}
Expanding the second term gives
\begin{equation}
    \mathbb E\|\xi\|_M^2
    =\frac{1}{K^2}\sum_{k,l}\mathbb E\langle\xi_k,\xi_l\rangle_M
    =\frac{K\sigma^2+K(K-1)r\sigma^2}{K^2}=\frac{1-r}{K}\sigma^2+r\sigma^2.
\end{equation}
Therefore,
\begin{align}
    \mathbb E\|\widetilde\Ham^{(K)}-Q\|_M^2 = \|b\|_M^2
    +\frac{1-r}{K}\sigma^2
    +r\sigma^2.
\end{align}
This expression separates the terminal error into squared bias, a component reduced by averaging, and a component retained because of correlation between steps.

For the disagreement statistic, the standard variance identity gives
\begin{equation}
    D_M^2=\frac{1}{K}\sum_{k=0}^{K-1}\|\xi_k\|_M^2
    -\left\|\frac{1}{K}\sum_{k=0}^{K-1}\xi_k\right\|_M^2.
\end{equation}
Taking expectations and substituting the preceding result yields
\begin{equation}
    \mathbb E D_M^2=\frac{K-1}{K}(1-r)\sigma^2.
\end{equation}
Hence $D_M^2$ measures precisely the component of the centered step error that is removed by step averaging. When the step errors are strongly correlated, averaging provides little reduction and the disagreement is correspondingly small. When their correlations are weaker, both the averaging benefit and the expected disagreement increase.

Note that no assumption of identical step distributions, equal pairwise correlations, or independence is required. Step-dependent mean offsets are included in $\sigma^2$ and $r$. Positive semidefiniteness of the expected Gram matrix, together with the Cauchy--Schwarz inequality, implies
\begin{equation}
    -\frac{1}{K-1}\le r\le 1.
\end{equation}
If $\sigma^2=0$, then $\xi_k=0$ almost surely on all valid coordinates. In this degenerate case,
\begin{equation}
    \mathbb E\|\widetilde H^{(K)}-Q\|_M^2=\|b\|_M^2,
    \qquad
    D_M^2=0,
\end{equation}
and $r$ is left undefined.
\end{proof}

\paragraph{Finite-sample estimation.}
The quantities reported in Table~\ref{tab:decomposition} and Fig.~\ref{fig:decompK} are estimated by pooling all valid coordinate occurrences in the test set. Let $\mathcal I_a$ be the set of test structures containing coordinate $a$, let $C_a=|\mathcal I_a|$, and let
\begin{equation}
    N=\sum_a C_a=\sum_s\|M_s\|_1
\end{equation}
be the total number of valid occurrences.

For each valid structure-coordinate pair, define the terminal normalized error
\begin{equation}
    d_{s,a}
    =
    \frac1K\sum_{k=0}^{K-1}
    \left(q_{s,k,a}-Q_{s,a}\right),
\end{equation}
and its coordinate-wise sample mean
\begin{equation}
    \widehat b_a
    =
    \frac1{C_a}\sum_{s\in\mathcal I_a}d_{s,a}.
\end{equation}
For $C_a\ge2$, let
\begin{equation}
    s_a^2
    =
    \frac1{C_a-1}
    \sum_{s\in\mathcal I_a}
    \left(d_{s,a}-\widehat b_a\right)^2
\end{equation}
be the corresponding unbiased sample variance.

If $b_a=\mathbb E[d_{s,a}\mid (M_s)_a=1]$, then, conditional on $C_a$ and under independent sampling of the test structures,
\begin{equation}
    \mathbb E\!\left[C_a\widehat b_a^2\mid C_a\right]
    =
    C_ab_a^2
    +
    \operatorname{Var}\!\left(d_{s,a}\mid (M_s)_a=1\right).
\end{equation}
Thus, the direct plug-in estimate of the pooled squared bias is upward biased. We estimate this excess by
\begin{equation}
    \widehat\epsilon
    =
    \frac1N\sum_{a:C_a\ge2}s_a^2
\end{equation}
and use
\begin{equation}
    \widehat{\|b\|_M^2}
    =
    \frac1N\sum_a C_a\widehat b_a^2
    -
    \widehat\epsilon .
\end{equation}

The same estimation of $b_a$ biases the pooled centered-moment estimates downward. We therefore add $\widehat\epsilon$ to the plug-in estimates of both $\sigma^2$ and $r\sigma^2$, after centering each coordinate at $\widehat b_a$. We denote the resulting corrected estimates by $\widehat{\sigma^2}$ and $\widehat{r\sigma^2}$. When $\widehat{\sigma^2}>0$, the reported correlation parameter is
\begin{equation}
    \widehat r
    =
    \frac{\widehat{r\sigma^2}}
         {\widehat{\sigma^2}}.
\end{equation}

These corrections preserve the empirical decomposition exactly:
\begin{equation}
    \frac1N
    \sum_a\sum_{s\in\mathcal I_a}d_{s,a}^2
    =
    \widehat{\|b\|_M^2}
    +
    \frac{
        \widehat{\sigma^2}
        -
        \widehat{r\sigma^2}
    }{K}
    +
    \widehat{r\sigma^2}.
\end{equation}
Indeed, subtracting $\widehat\epsilon$ from the squared-bias estimate and adding it to the cross-step component cancel in this expression, while adding the same correction to $\widehat{\sigma^2}$ and $\widehat{r\sigma^2}$ leaves their difference unchanged. Consequently, the estimated $K$-reducible component and expected dispersion are also unchanged.

For coordinates with $C_a=1$, the variance cannot be estimated and no correction is applied. Depending on the dataset, coordinates eligible for correction account for approximately $93\%$--$99\%$ of all valid occurrences.

 \section{Reproducibility details}

This appendix specifies the datasets and evaluation conventions, the Hamiltonian representation used by the equivariant field, and the training and inference settings of the reported checkpoints.

\subsection{Datasets and evaluation protocol}
\label{app:setup}

\paragraph{Datasets and splits.}
We evaluate HIVE on four periodic Hamiltonian benchmarks. Table~\ref{tab:datasets-splits} summarizes their labels, electronic-structure codes, and data splits. The monolayer datasets are those of DeepH-E3~\citep{deephe3_2023}. Each graphene frame contains 72 carbon atoms and 936 orbitals, using the OpenMX~\citep{Ozaki2003openmx} $s^2p^2d^1$ carbon basis. Each MoS$_2$ frame contains 25 Mo atoms, 50 S atoms, and 1125 orbitals, and the basis is $s^3p^2d^2$ for Mo and $s^2p^2d^1$ for S. The PBE bilayer dataset is the non-twisted bilayer graphene dataset released with DeepH-E3. The HSE06 bilayer dataset is that of DeepH-hybrid~\citep{deephhybrid_2024}, computed with ABACUS~\citep{Pengfei2016abacus}.

For every benchmark, we use the released structures, Hamiltonian labels, and Hamiltonian pair keys. The corresponding electronic-structure settings are given by the source publications: \citet{deephe3_2023} for the OpenMX/PBE benchmarks and \citet{deephhybrid_2024} for the ABACUS/HSE06 benchmark.

\begin{table}[ht]
\centering
\caption{Datasets used in the experiments, with splits reported as train/validation/test.}
\label{tab:datasets-splits}
\small
\setlength{\tabcolsep}{5pt}
\begin{tabular}{lccc}
\toprule
Dataset & Labels/code & Frames & Split \\
\midrule
Monolayer graphene
& PBE/OpenMX & 450 & 270/90/90 \\
Monolayer MoS$_2$
& PBE/OpenMX & 500 & 300/100/100 \\
Bilayer graphene (PBE)
& PBE/OpenMX & 300 & 180/60/60 \\
Bilayer graphene (HSE)
& HSE06/ABACUS & 1000 & 600/200/200 \\
\bottomrule
\end{tabular}
\end{table}

\paragraph{Baseline provenance.}
\label{app:baseline-provenance}
The values in Table~\ref{tab:accuracy} are quoted from the literature rather than recomputed. The monolayer DeepH, DeepH-E3, and DeepH-2 values are taken from Table~1 of \citet{deeph2_2024}, and the Hot-Ham values from Table~1 of \citet{hotham_2025}. The DeePTB entries are for the 4.5M-parameter SLEM model in Table~1 of \citet{slem_2024}; the HamGNN entries are the 2.8M-parameter third-party retrainings reported in the same table. For bilayer graphene with PBE labels, the Hot-Ham value is taken from its abstract, while the DeepH and DeepH-E3 entries marked $^{\ddagger}$ are third-party retrainings reported by \citet{deeph2_2024}. For bilayer graphene with HSE06 labels, the DeepH-hybrid value is the test-set MAE reported by \citet{deephhybrid_2024}. Thus, $^{\ddagger}$ consistently denotes a result obtained by a third party rather than by the original authors.

\paragraph{Canonical blocks and orbital mask.}
Graph edges correspond to the $(i,j,\bm R)$ keys present in the released Hamiltonians. The prediction target contains every on-site block and one canonical orientation of each off-site pair. The retained orientation is selected deterministically from the atom indices and integer cell offset, and is therefore unchanged by a rotation of the structure. For heterogeneous species, all blocks use a common padded layout. The binary mask $M$ selects the physically valid orbital entries. Padding is applied to complete orbital shells, so the mask contains complete angular-momentum multiplets and commutes with the rotation action used below.

\paragraph{Evaluation metric.}
Dataset-level Hamiltonian MAE is computed by pooling all valid canonical entries,
\begin{equation}
\mathrm{MAE}=\frac{
\displaystyle
\sum_s\sum_a (M_s)_a
\left|
\widehat{\Ham}_{s,a}-\Ham^\star_{s,a}
\right|
}{
\displaystyle
\sum_s\lVert M_s\rVert_1
}.
\label{eq:mae}
\end{equation}
On-site blocks are included, and each Hermitian off-site pair is counted once. When a per-structure error is required, as in the reliability experiments, the same expression is evaluated for a single structure. The decomposition in Table~\ref{tab:decomposition} is evaluated at $K=8$ using the pooled, finite-sample-corrected estimators of Appendix~\ref{app:correlated-temporal-average}. The common-bias, $K$-reducible, and cross-step components are divided by the empirical terminal MSE; the correlation parameter $r$ is reported without this normalization.

\paragraph{Comparison with published metrics.}
The DeepH-E3 implementation uses the same element-wise masked error but differs in two aggregation conventions. First, it averages per-structure MAEs, whereas Eq.~\eqref{eq:mae} pools all valid entries. On our test sets, the resulting relative differences are $0.000\%$ for graphene, $0.020\%$ for MoS$_2$, and $0.023\%$ for bilayer graphene with PBE labels. Second, DeepH-E3 retains both directed blocks of an off-site pair, whereas we retain one. Because the two errors are equal under Eq.~\eqref{eq:herm}, this leaves each off-site error unchanged but gives off-site entries slightly greater weight relative to on-site entries.

DeepH-E3 reports separate atom-pair-type averages for MoS$_2$; these are not identical to either pooled convention, so we quote them as published. DeepH-hybrid uses the DeepH-E3 evaluation implementation, and the same qualification applies to its HSE06 result.

\subsection{Hamiltonian representation and symmetry constraints}
\label{app:H-representation-symmetry}

\paragraph{Hermiticity.}
We use a real orbital basis without spin-orbit coupling. Hermiticity therefore reduces to
\begin{equation}
    \Ham_{ji}(-\R)=\Ham_{ij}(\R)^{\!\top}.
    \label{eq:herm}
\end{equation}
For an off-site pair, the model predicts only its canonical orientation; the reverse block is obtained by transposition, so Eq.~\eqref{eq:herm} holds exactly. For on-site blocks, their symmetry is not imposed explicitly and is instead learned from the symmetric training targets.

\paragraph{Rotation action.}
Let $D^{(i)}(g)$ denote the direct sum of the orbital rotation matrices associated with atom $i$. The action of a rotation $g$ on a Hamiltonian-like block field $X$ is
$(\mathcal T_gX)_{ij}(\bm R):=D^{(i)}(g)\,X_{ij}(\bm R)\,D^{(j)}(g)^{\!\top}$. Writing $g\mathcal S$ for the rotated structure, the target satisfies
\begin{equation}
    \Ham^{g\mathcal S}_{ij}(g\R)
    =D^{(i)}(g)\,\Ham^{\mathcal S}_{ij}(\R)\,D^{(j)}(g)^{\!\top}.
    \label{eq:equivariance}
\end{equation}
The canonical half-edge rule depends only on atom indices and integer cell offsets, so it is invariant under $g$. Because the orbital mask contains complete angular-momentum multiplets,
\begin{equation}
    \mathcal T_g(X\odot M)=(\mathcal T_gX)\odot M,
    \qquad
    \lVert \mathcal T_gX\rVert_M=\lVert X\rVert_M.
\end{equation}
These properties are the ones used in the rotation-invariance argument of Appendix~\ref{app:temporal-decomposition}.

\paragraph{Component-wise equivariant encoding.}
The interaction network operates on irreducible $SO(3)$ features rather than directly on LCAO matrix elements. For orbitals with angular degrees $l_\mu$ and $l_\nu$, the decoder reconstructs a Hamiltonian block using the Clebsch--Gordan decomposition,
\begin{equation}
    \Ham^{(l_\mu l_\nu)}_{\mu\nu}=\sum_{L=|l_\mu-l_\nu|}^{l_\mu+l_\nu}\sum_MC^{\,l_\mu l_\nu L}_{\;m_\mu m_\nu M}f_M^{(L)}\equiv\mathcal D(f),
    \label{eq:decoder}
\end{equation}
where $\mu=(n_\mu,l_\mu,m_\mu)$ and $\nu=(n_\nu,l_\nu,m_\nu)$ are composite orbital indices. Here $C$ denotes the normalized Wigner-$3j$ coefficients implemented in e3nn~\citep{e3nn}, rather than unit-normalized Clebsch--Gordan coefficients. With this convention,  
\begin{equation}
    N_L=\sum_{m_\mu m_\nu}\bigl(C^{\,l_\mu l_\nu L}_{\;m_\mu m_\nu M}\bigr)^2=\frac{1}{2L+1}.
\end{equation}

The encoder is the corresponding normalized projection,
\begin{equation}
    f^{(L)}_M=\frac{1}{N_L}\sum_{m_\mu,m_\nu}C^{\,l_\mu l_\nu L}_{\;m_\mu m_\nu M}\Ham_{\mu\nu}^{(l_\mu l_\nu)},
    \qquad
    \mathcal E\circ\mathcal D=\mathrm{id}.
    \label{eq:encoder}
\end{equation}
For degree $l$, the encoder produces $n_l$ orbital-pair slots. A learned degree-preserving lift maps these slots to the network channels:
\begin{equation}
    \big[\mathcal U f\big]^{(l)}_{c,m}=\frac{1}{\sqrt{n_l}}\sum_{k=1}^{n_l}W^{(l)}_{ck}f^{(l)}_{k,m}.
\end{equation}
The factor $n_l^{-1/2}$ keeps the feature scale approximately independent of the number of slots. Separate lifts $\mathcal U_{\mathrm n}$ and $\mathcal U_{\mathrm e}$ are used for on-site node blocks and off-site edge blocks, respectively.

\subsection{Architecture, optimization, and inference}
\label{app:training}

\paragraph{Shared equivariant field.}
Each evaluation of the vector field uses a fixed-depth equivariant interaction network with edge updates enabled. The network combines the $SO(2)$ convolution of eSCN~\citep{escn2023} with the equivariant attention mechanism of EquiformerV2~\citep{equiformerv2}. Its complete parameter set is shared across every rollout step.

The path coordinate is represented by a sinusoidal embedding followed by a two-layer MLP~\citep{cspnet},
\begin{equation}
    \gamma(t)_{2j}=\sin(\omega_jt),
    \qquad
    \gamma(t)_{2j+1}=\cos(\omega_jt),
    \qquad
    \tau(t)=\mathrm{MLP}(\gamma(t)).
\label{eq}
\end{equation}
Because $t$ is a scalar, $\tau(t)$ is added only to the $l=0$ channels. The MLP output layer is initialized to zero. Table~\ref{tab:arch-hparams} gives the architecture and optimization settings of each reported checkpoint.

\begin{table}[ht]
\centering
\caption{Architecture and optimization hyperparameters of the final
checkpoints used in Table~\ref{tab:accuracy}.}
\label{tab:arch-hparams}
\scriptsize
\setlength{\tabcolsep}{3pt}
\begin{tabular}{lcccc}
\toprule
& \shortstack{Monolayer\\Graphene} & \shortstack{Monolayer\\MoS$_2$} & \shortstack{Bilayer\\Graphene (PBE)} & \shortstack{Bilayer\\Graphene (HSE)} \\
\midrule
Spherical order $l_{\max}$       & 5 & 4 & 5 & 4 \\
Feature channels                 & 128 & 192 & 128 & 128 \\
Interaction blocks               & 2 & 2 & 2 & 2 \\
Radial basis functions           & 128 & 128 & 128 & 128 \\
Radial MLP hidden widths         & $[64,64]$ & $[64,64]$ & $[64,64]$ & $[64,64]$ \\
Node attention heads             & 4 & 4 & 4 & 4 \\
Controller layers                & 2 & 2 & 2 & 2 \\
Edge envelope $r_{\max}$ (\AA)   & 7.0 & 7.2 & 7.0 & 7.0 \\
Node cutoff (\AA)                & 5.0 & 5.0 & 5.0 & 5.0 \\
Hermiticity half-edge constraint & yes & yes & yes & yes \\
Parameters                       & 105.9M & 143.6M & 105.9M & 64.5M \\
\midrule
Optimizer                        & AdamW & AdamW & AdamW & AdamW \\
Initial learning rate            & $10^{-4}$ & $10^{-4}$ & $10^{-4}$ & $10^{-4}$ \\
Weight decay                     & 0 & 0 & 0 & 0 \\
LR schedule                      & Plateau & Plateau & Plateau & Plateau \\
Gradient-norm clip               & 0.5 & 0.5 & 0.5 & 0.5 \\
Batch size / loss                & 1 / MSE & 1 / MSE & 1 / MSE & 1 / MSE \\
Max training epochs              & 3000 & 3000 & 3000 & 3000 \\
$\sigma_H$ (Ry)                  & 0.08910 & 0.10013 & 0.06324 & 0.06028 \\
\bottomrule
\end{tabular}
\end{table}

\paragraph{Target normalization.}
The scale $\sigma_H$ in Sec.~\ref{sec:masked-state-space} is computed once, before optimization, as the standard deviation of the valid canonical Hamiltonian entries in the first shuffled training batch. Because the batch size is one, this estimate uses one training structure. It is then frozen, stored in the checkpoint, and reused during both training and inference. The exact value for each checkpoint is reported in Table~\ref{tab:arch-hparams}; Hamiltonians are stored in Rydberg throughout.

\paragraph{Optimization and checkpoint selection.}
Training minimizes Eq.~\eqref{eq:linear} with AdamW~\citep{loshchilov2018adamw}, batch size one, initial learning rate $10^{-4}$, zero weight decay, and gradient-norm clipping at $0.5$. Each training example draws one independent $t\sim\mathcal U(0,1)$ and requires one field evaluation. Validation uses explicit Euler integration with $K=4$, and the checkpoint with the lowest validation MAE at this step count is retained. The model parameters are then held fixed for every reported inference-time comparison.

\paragraph{Inference protocol and step-count sweep.}
Inference uses float32 arithmetic, batch size one, and the uniform explicit Euler update in Eq.~\eqref{eq:euler}. Table~\ref{tab:accuracy} and all error-ranking experiments use $K=8$ unless stated otherwise. The step-count sweep varies only $K$; the checkpoint, model parameters, and test structures remain fixed. Table~\ref{tab:k-sweep} reports all test frames: 90 for monolayer graphene, 100 for monolayer MoS$_2$, 60 for bilayer graphene with PBE labels, and 200 for bilayer graphene with HSE06 labels.

\begin{table}[ht]
\caption{Test-set Hamiltonian MAE (meV) against the number of Euler steps $K$,
at fixed weights. The best value in each column is bold.}
\label{tab:k-sweep}
\centering
\small
\setlength{\tabcolsep}{6pt}
\begin{tabular}{ccccc}
\toprule
$K$ & \shortstack{Monolayer\\Graphene} & \shortstack{Monolayer\\MoS$_2$} & \shortstack{Bilayer\\Graphene (PBE)} & \shortstack{Bilayer\\Graphene (HSE)} \\
\midrule
1   & 0.0815 & 0.1119 & 0.1325 & 0.1409 \\
2   & 0.0708 & 0.0763 & 0.1209 & 0.1204 \\
4   & 0.0675 & 0.0653 & 0.1179 & 0.1129 \\
8   & 0.0665 & 0.0626 & \textbf{0.1172} & 0.1100 \\
16  & 0.0662 & 0.0620 & \textbf{0.1172} & 0.1086 \\
32  & 0.0661 & \textbf{0.0618} & 0.1174 & 0.1079 \\
64  & \textbf{0.0660} & \textbf{0.0618} & 0.1175 & 0.1075 \\
128 & \textbf{0.0660} & \textbf{0.0618} & 0.1176 & \textbf{0.1074} \\
\bottomrule
\end{tabular}
\end{table}
 \section{Additional reliability analysis}
\subsection{DFT-labelled structural perturbations}
\label{app:indicator}

\paragraph{Protocol.}
We evaluate $D_M$ on controlled structural shifts for which new DFT labels are available. For each PBE benchmark, we select the first eighteen validation structures from the split generated with seed $42$. For every parent structure, we draw one isotropic Gaussian displacement pattern and scale it to
$\varsigma\in\{0,0.03,0.1,0.3,1.0\}$~\AA, producing $90$ structures per system. Using the same pattern at every level isolates the effect of displacement magnitude. 

We recompute their Hamiltonians with OpenMX~4.0~\citep{Ozaki2003openmx}, using the settings of the released datasets~\citep{deeph_2022}. When a displaced atom leaves the unit cell, its unwrapped coordinate is retained while rebuilding the edge list, so the lattice-translation indices remain consistent with the OpenMX output. Predictions use the checkpoints of Table~\ref{tab:accuracy} with $K=8$. None of these displaced structures or their new labels is used for training.

\paragraph{In-distribution reference.}
On the original test splits, the Spearman correlation between $D_M$ and per-structure MAE is $0.902$ for graphene ($n=90$), $0.705$ for MoS$_2$ ($n=100$), and \rev{$0.425$} for bilayer graphene with PBE labels ($n=60$)\rev{; these values are reproduced across three independently trained models in Table~\ref{tab:review-seeds}}. We also measure selective-prediction performance using the risk--coverage curve~\citep{Geifman2017selective}. After sorting structures from smallest to largest score, let $R(c)$ be the element-weighted masked MAE of the most confident fraction $c$. We define
\begin{equation}
    \label{eq:aurc}
    \rho_{\mathrm{rec}}:=\frac{A_{\mathrm{rand}}-A_{D_M}}{A_{\mathrm{rand}}-A_{\mathrm{oracle}}},
    \qquad
    A=\frac{1}{n}\sum_{k=1}^{n}R(k/n),
\end{equation}
where $A_{\mathrm{oracle}}$ is obtained by sorting on the true MAE and $A_{\mathrm{rand}}$ is averaged over $1000$ random orderings. Ordering by $D_M$ recovers $93.6\%$, $77.5\%$, and $56.9\%$ of the oracle reduction for graphene, MoS$_2$, and bilayer graphene, respectively.

\paragraph{Ranking under structural shift.}
Across the five displacement levels, the true error spans approximately three orders of magnitude. The pooled Spearman correlation between $D_M$ and MAE is $0.981$--$0.988$ across the three systems. Thus, the score preserves the broad ordering of prediction difficulty under this controlled shift. However, note that the scale of the score is not calibrated, and Table~\ref{tab:calibration} shows that the ratio of mean MAE to mean $D_M$ varies from $2.4$ to $9.4$ across systems and displacement levels. We therefore interpret $D_M$ as an error-ranking score, not as a numerical estimate of the prediction error or a confidence interval.

\paragraph{DFT relabelling control.}
The $\varsigma=0$ structures are geometrically identical to their released counterparts and provide a direct check of the relabelling pipeline. Without involving the model, the newly computed and released Hamiltonians differ by $0.102$\,meV for graphene, $0.182$\,meV for MoS$_2$, and $0.055$\,meV for bilayer graphene, pooled over the eighteen structures in each system. These label-to-label differences set the error floor of the $\varsigma=0$ experiment. They explain why the $\varsigma=0$ prediction errors ($0.147$, $0.204$, and $0.131$\,meV) exceed those on the released test splits ($0.067$, $0.063$, and $0.117$\,meV); at the shifted displacement levels they are negligible.

\begin{table}[ht]
\centering
\caption{True Hamiltonian errors and stepwise-consistency score $D_M$ on
displaced structures with newly computed DFT labels ($K=8$; mean $\pm$
standard deviation over eighteen structures per level; meV).}
\label{tab:calibration}
\small
\begin{tabular}{llcccc}
\toprule
System & $\varsigma$ (\AA) & MAE & RMSE & $D_M$ & MAE$/D_M$ \\
\midrule
Graphene & 0    & $0.147\pm0.016$ & $0.42\pm0.03$  & $0.034\pm0.008$ & 4.4 \\
         & 0.03 & $4.53\pm1.42$   & $13.3\pm3.5$   & $0.610\pm0.129$ & 7.4 \\
         & 0.1  & $24.4\pm3.3$    & $82.3\pm10.9$  & $3.76\pm0.75$   & 6.5 \\
         & 0.3  & $145.4\pm11.1$  & $426\pm33$     & $27.2\pm3.7$    & 5.4 \\
         & 1.0  & $248.4\pm14.8$  & $698\pm60$     & $61.6\pm4.3$    & 4.0 \\
\midrule
MoS$_2$  & 0    & $0.204\pm0.004$ & $0.38\pm0.01$  & $0.065\pm0.007$ & 3.2 \\
         & 0.03 & $0.784\pm0.152$ & $2.03\pm0.92$  & $0.159\pm0.023$ & 4.9 \\
         & 0.1  & $14.7\pm3.1$    & $57.4\pm11.9$  & $1.75\pm0.36$   & 8.4 \\
         & 0.3  & $132.3\pm12.1$  & $416\pm45$     & $14.0\pm1.5$    & 9.4 \\
         & 1.0  & $330.7\pm16.7$  & $1069\pm75$    & $40.0\pm3.9$    & 8.3 \\
\midrule
Bilayer graphene (PBE) & 0    & $0.131\pm0.017$ & $0.38\pm0.09$  & $0.054\pm0.004$ & 2.4 \\
         & 0.03 & $0.377\pm0.115$ & $1.70\pm0.74$  & $0.125\pm0.030$ & 3.0 \\
         & 0.1  & $9.86\pm1.45$   & $47.4\pm10.6$  & $2.27\pm0.43$   & 4.3 \\
         & 0.3  & $63.0\pm4.7$    & $259\pm26$     & $16.3\pm1.3$    & 3.9 \\
         & 1.0  & $116.2\pm8.5$   & $464\pm52$     & $31.6\pm2.2$    & 3.7 \\
\bottomrule
\end{tabular}
\end{table}

\begin{figure}[ht]
\centering
\includegraphics[width=\textwidth]{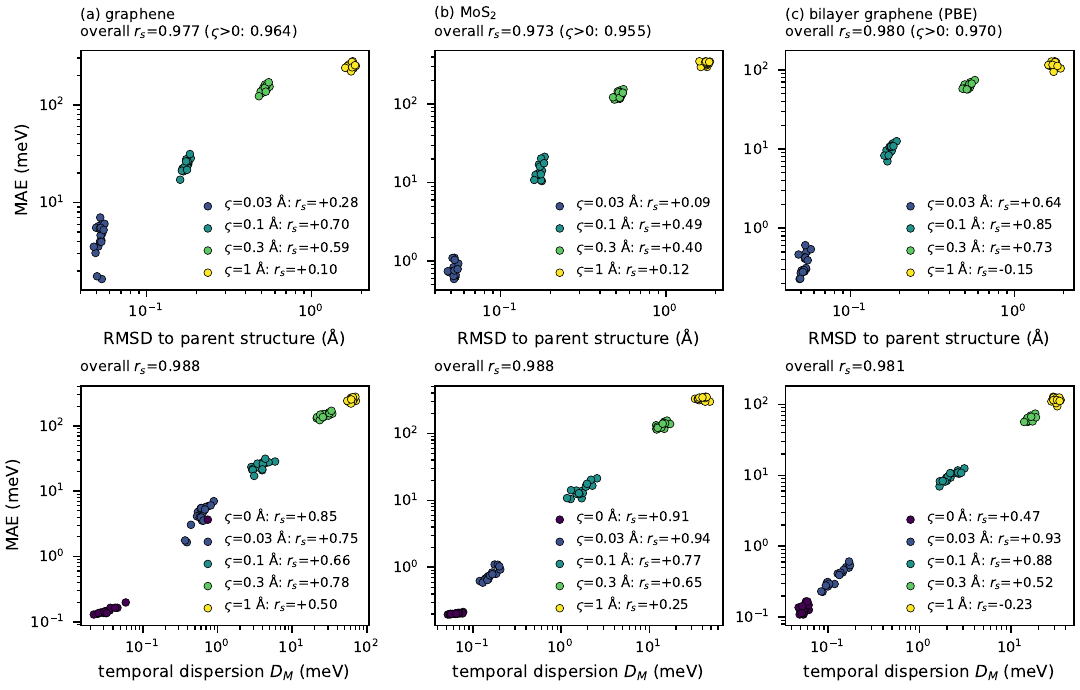}
\caption{Per-structure MAE against the realised displacement RMSD (top row)
and against $D_M$ (bottom row) on the $90$ relabelled structures of each
system, coloured by displacement level; legends give the within-level Spearman
correlation. Both quantities separate the levels; within a level, $D_M$ orders
the structures better than RMSD in most cells.}
\label{fig:rmsd-control}
\end{figure}

\paragraph{Geometric-displacement control.}
Because displacement level and prediction error both increase with $\varsigma$, a high correlation pooled across all $90$ structures does not by itself show that a score captures model-specific error. Indeed, any quantity monotone in $\varsigma$ could produce a similar result. We therefore compare $D_M$ with the realized displacement RMSD, computed from each perturbed structure and its undisplaced parent without alignment. As expected, displacement RMSD has a pooled Spearman correlation of at least $0.97$ with MAE in every system. Within a fixed displacement level, however, it provides little ordering information: for an isotropic Gaussian displacement over $3N$ coordinates, the RMSD fluctuates by only approximately $1/\sqrt{6N}\simeq4\%$ around its mean, whereas the prediction error varies by $5\%$--$31\%$. Across the twelve nonzero system--level combinations, $D_M$ has a higher within-level correlation with MAE than displacement RMSD in nine cases, with the clearest separation at $\varsigma=0.03$~\AA. The within-level correlation between RMSD and $D_M$ is below $0.8$ in every cell and is typically between $0.1$ and $0.7$. Therefore, we can conclude that $D_M$ is not simply a proxy for displacement magnitude. These observations are summarized in Fig.~\ref{fig:rmsd-control}, which shows the two scatters.

\begin{table}[ht]
\centering
\caption{Within-level Spearman correlations on the displaced structures of
Fig.~\ref{fig:rmsd-control} ($18$ structures per cell, $K=8$).
RMSD is the realised displacement of each structure from its undisplaced
parent; it is identically zero at $\varsigma=0$. The last column gives the
relative spread (std/mean) of RMSD within the level.}
\label{tab:rmsd-control}
\small
\begin{tabular}{llcccc}
\toprule
System & $\varsigma$ (\AA) & $r_s(\mathrm{RMSD},\mathrm{MAE})$ & $r_s(D_M,\mathrm{MAE})$ & $r_s(\mathrm{RMSD},D_M)$ & RMSD std/mean \\
\midrule
Graphene & pooled & $0.977$ & $0.988$ & $0.976$ & --- \\
         & 0    & ---     & $0.85$ & ---     & --- \\
         & 0.03 & $0.28$  & $0.75$ & $0.14$  & $0.037$ \\
         & 0.1  & $0.70$  & $0.66$ & $0.39$  & $0.037$ \\
         & 0.3  & $0.59$  & $0.78$ & $0.72$  & $0.037$ \\
         & 1.0  & $0.10$  & $0.50$ & $0.28$  & $0.037$ \\
\midrule
MoS$_2$  & pooled & $0.973$ & $0.988$ & $0.974$ & --- \\
         & 0    & ---     & $0.91$ & ---     & --- \\
         & 0.03 & $0.09$  & $0.94$ & $0.23$  & $0.037$ \\
         & 0.1  & $0.49$  & $0.77$ & $0.43$  & $0.037$ \\
         & 0.3  & $0.40$  & $0.65$ & $0.53$  & $0.037$ \\
         & 1.0  & $0.12$  & $0.25$ & $0.12$  & $0.037$ \\
\midrule
\begin{tabular}[t]{@{}l@{}}Bilayer graphene\\(PBE)\end{tabular} & pooled & $0.980$ & $0.981$ & $0.975$ & --- \\
         & 0    & ---     & $0.47$ & ---     & --- \\
         & 0.03 & $0.64$  & $0.93$ & $0.53$  & $0.043$ \\
         & 0.1  & $0.85$  & $0.88$ & $0.76$  & $0.043$ \\
         & 0.3  & $0.73$  & $0.52$ & $0.44$  & $0.043$ \\
         & 1.0  & $-0.15$ & $-0.23$ & $-0.30$ & $0.043$ \\
\bottomrule
\end{tabular}
\end{table}

\subsection{What the score can and cannot measure}

\paragraph{Detectable error component.}
The dispersion is computed from outputs already produced by the rollout and therefore requires no additional field evaluations. Its limitation follows directly from Proposition~\ref{prop:correlated-temporal-average}, $\mathbb E D_M^2=\frac{K-1}{K}(1-r)\sigma^2$. Thus, $D_M^2$ measures the non-common component removed when the individual step estimates are averaged. At $K=8$, this quantity corresponds to $3.3\%$ of terminal MSE for monolayer graphene, $43.8\%$ for MoS$_2$, $2.4\%$ for bilayer graphene with PBE labels, and $7.7\%$ for bilayer graphene with HSE06 labels. These percentages should not be interpreted as error that remains removable by extending the rollout, as averaging has already removed a fraction $(K-1)/K$ of the non-common component. The component retained in the terminal error is $\mathbb E[D_M^2]/(K-1)$, which gives the $K$-reducible row of Table~\ref{tab:decomposition}: $0.5\%$, $6.3\%$, $0.3\%$, and $1.1\%$ of terminal MSE, respectively. The remaining error is common bias or cross-step-correlated error. Because these contributions affect all step estimates similarly, they are invisible to any score based only on their disagreement. A large $D_M$ therefore signals unreliability, but a small $D_M$ does not guarantee accuracy. Figure~\ref{fig:decompK}(b) additionally shows that the observable component changes smoothly over the tested range of $K$ and does not collapse as the rollout becomes longer.

\paragraph{Step-dependent mean errors.}
Proposition~\ref{prop:correlated-temporal-average} centres all steps on the step-averaged bias $b$. Consequently, a systematic difference between the mean errors of individual steps is included in $\sigma^2$ and $r$. To quantify this contribution, let $\delta_k=q_k-Q$ be the error of step $k$ and
\[
b_k=\mathbb E[\delta_k],
\qquad
b=\frac1K\sum_k b_k.
\]
Then
\[
\mathbb E D_M^2=\frac1K\sum_k\|b_k-b\|_M^2
+\mathbb E\Bigl[\frac1K\sum_k\|\delta_k-b_k\|_M^2-\Bigl\|\frac1K\sum_k(\delta_k-b_k)\Bigr\|_M^2\Bigr].
\]
The first term is the dispersion caused by differences between the stepwise mean errors. Its largest contribution comes from the first evaluation at the uninformative initial iterate $\widetilde H^{(0)}=0$, consistent with the analysis in Appendix~\ref{app:depth}. Table~\ref{tab:bias-spread} shows that this term accounts for approximately $4\%$--$5\%$ of $\mathbb E[D_M^2]$ for monolayer and bilayer graphene and $11\%$--$14\%$ for MoS$_2$, with little dependence on $K$. Most of the score therefore reflects structure-dependent disagreement remaining after the stepwise mean offsets are removed, rather than a fixed offset between rollout positions.

\begin{table}[ht]
\centering
\caption{Per-step bias spread $K^{-1}\sum_k\|b_k-b\|_M^2$ as a percentage of
$\mathbb E D_M^2$, on the test split of each released PBE checkpoint. A value of
zero would mean that every step of the rollout has the same mean error.}
\label{tab:bias-spread}
\small
\begin{tabular}{lccccccc}
\toprule
System & $K=2$ & $4$ & $8$ & $16$ & $32$ & $64$ & $128$ \\
\midrule
Graphene & 4.8 & 4.6 & 4.6 & 4.5 & 4.5 & 4.5 & 4.5 \\
MoS$_2$ & 13.7 & 13.2 & 12.2 & 11.4 & 11.0 & 10.8 & 10.7 \\
Bilayer graphene (PBE) & 5.1 & 4.8 & 4.6 & 4.5 & 4.6 & 4.6 & 4.6 \\
\bottomrule
\end{tabular}
\end{table}

\subsection{Comparison with an independently trained ensemble}
\label{app:ensemble}

We compare $D_M$ with the disagreement of three independently trained models for each PBE system. The models use seeds $0$, $1$, and $2$, with seed $0$ corresponding to the released checkpoint. All members are evaluated with $K=8$ on the same $90$ relabelled structures used above.

Let $\widehat{\Ham}_m$ be the terminal prediction of member $m$. We define
\begin{equation}
    D_E^2:=\frac{1}{3}\sum_{m=1}^{3}\bigl\|\widehat\Ham_m-\overline{\widehat\Ham}\bigr\|_M^2 ,
    \qquad 
    \overline{\widehat\Ham}:=\frac{1}{3}\sum_m \widehat\Ham_m ,
\end{equation}
The two scores rank errors similarly. The correlations $r_s(D_E,\mathrm{MAE})$ are $0.987$, $0.984$, and $0.989$ for monolayer graphene, MoS$_2$, and bilayer graphene, compared with $0.988$, $0.988$, and $0.981$ for $D_M$.

On bilayer graphene, $D_E$ is numerically closer to the MAE scale: the ratio $\mathrm{MAE}/D_E$ ranges from $0.7$ to $1.8$, compared with $2.4$--$4.3$ for $\mathrm{MAE}/D_M$. Neither score is calibrated, however. Across displacement levels, the former ratio changes by a factor of $2.6$, compared with $1.8$ for the latter.

The ensemble-mean prediction has $3.3\%$--$4.2\%$ lower MAE than the mean MAE of its individual members. This gain comes at substantially greater cost: the ensemble requires three trained models and $24$ field evaluations per structure, compared with one model and eight evaluations for $D_M$. \rev{The three members are trained separately, so the ensemble also costs roughly three times the training of one HIVE model.} Because the ensemble members received unequal training budgets, we use this experiment only to compare their error-ranking signals, not their attainable predictive accuracy.

\subsection{Active learning pilot}
\label{app:selection}

\paragraph{Candidate and held-out sets.}
We next test whether $D_M$ can guide the selection of structures for labelling. Candidate structures are generated with $\varsigma=0.03$~\AA\ from validation parents not used in Appendix~\ref{app:indicator}. Each of $50$ parents is displaced twice, producing $100$ newly labelled candidates per system.

For bilayer graphene, only $42$ unused validation parents remain after the structural-shift experiment, so the candidate parents include eight test structures. The held-out set uses $50$ different test parents and is disjoint from these eight. For every system, each held-out parent is displaced once with the same amplitude. All candidate and held-out structures are relabelled with OpenMX. No training structure is displaced, and the held-out labels are never used for selection, early stopping, or hyperparameter tuning. The whole-pool acquisition experiment combines the $100$ new candidates with the original training structures. We also evaluate acquisition restricted to the new candidates alone.

\begin{figure}[ht]
\centering
\includegraphics[width=\textwidth]{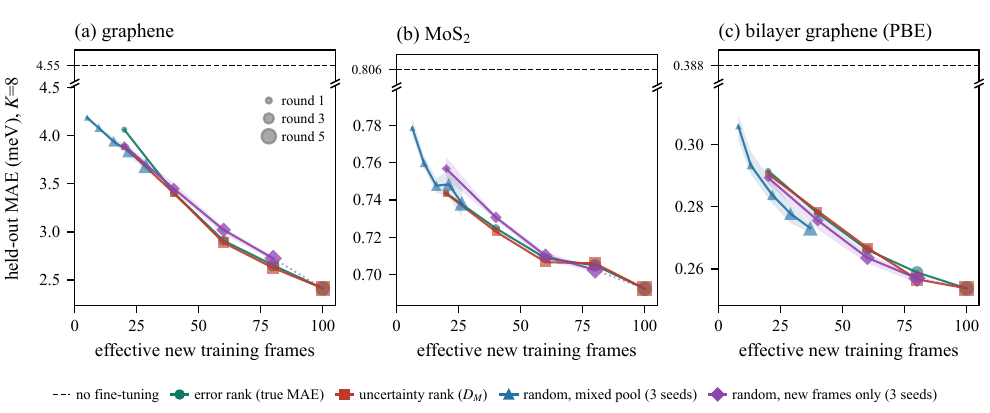}
\caption{Held-out MAE ($K=8$) against the number of new structures added.
Larger markers are later rounds; random rules show three-seed means with the
range shaded. The new-only random rule stops at round four, after which its
training set would match the $D_M$ rule (dotted segment). The $y$ axis is
broken.}
\label{fig:selection}
\end{figure}

\paragraph{Acquisition and fine-tuning.}
Starting from the released checkpoint, we perform five acquisition rounds. At each round, we select $20$ structures, reload the released checkpoint, and fine-tune for $20$ epochs using AdamW with a fixed learning rate of $2\times10^{-6}$. We compare four selection rules:
\begin{enumerate}
\item largest $D_M$;
\item largest true prediction error, used only as a label-informed reference;
\item random selection from the combined training and candidate pool; and
\item random selection from the new candidates only.
\end{enumerate}
The two random rules use three seeds. After each round, $D_M$ and true error are recomputed using the updated model before the next selection. Because whole-pool random selection can choose structures already present in the original training set, Fig.~\ref{fig:selection} reports the number of genuinely new structures added.

\begin{table}[ht]
\centering
\caption{Held-out MAE (meV, $K=8$) per round. Round $0$ is the model without
fine-tuning; parentheses give the new structures actually added by whole-pool
random selection.}
\label{tab:selection-rounds}
\small
\setlength{\tabcolsep}{4pt}
\begin{tabular}{llccccc}
\toprule
System & Round & New & Uncertainty ($D_M$) & Error rank & Random, pool & Random, new \\
\midrule
Graphene & 0 & 0 & 4.5500 & --- & --- & --- \\
 & 1 & 20 & 3.8854 & 4.0629 & 4.1889 (5) & 3.8970 \\
 & 2 & 40 & 3.4022 & 3.4053 & 4.0815 (10) & 3.4499 \\
 & 3 & 60 & 2.8891 & 2.9099 & 3.9403 (16) & 3.0219 \\
 & 4 & 80 & 2.6264 & 2.6543 & 3.8396 (22) & 2.7252 \\
 & 5 & 100 & 2.4141 & 2.4141 & 3.6865 (29) & --- \\
\midrule
MoS$_2$ & 0 & 0 & 0.8062 & --- & --- & --- \\
 & 1 & 20 & 0.7435 & 0.7436 & 0.7785 (6) & 0.7568 \\
 & 2 & 40 & 0.7231 & 0.7249 & 0.7598 (11) & 0.7308 \\
 & 3 & 60 & 0.7068 & 0.7089 & 0.7477 (16) & 0.7102 \\
 & 4 & 80 & 0.7061 & 0.7051 & 0.7484 (21) & 0.7026 \\
 & 5 & 100 & 0.6926 & 0.6926 & 0.7382 (26) & --- \\
\midrule
Bilayer graphene (PBE) & 0 & 0 & 0.3875 & --- & --- & --- \\
 & 1 & 20 & 0.2905 & 0.2915 & 0.3059 (8) & 0.2893 \\
 & 2 & 40 & 0.2786 & 0.2779 & 0.2934 (13) & 0.2756 \\
 & 3 & 60 & 0.2668 & 0.2662 & 0.2838 (22) & 0.2636 \\
 & 4 & 80 & 0.2567 & 0.2589 & 0.2778 (29) & 0.2570 \\
 & 5 & 100 & 0.2538 & 0.2538 & 0.2731 (37) & --- \\
\bottomrule
\end{tabular}
\end{table}

\paragraph{Results.}
Selection by $D_M$ directs acquisition away from structures that the model has already seen. Its held-out learning curve closely follows that of the label-informed true-error rule, despite requiring no candidate labels for ranking. When acquisition is restricted to unseen structures, however, this pilot does not show a consistent advantage over random selection. At the end of the experiment all new-only methods approach the same training set, so the new-only random curve is stopped after round four and its final convergence is shown only as a dotted segment. These results support $D_M$ as a mechanism for avoiding redundant labels in a mixed pool, but do not yet establish that it is superior to random acquisition within a uniformly novel pool. \rev{The pilot is too small to test this: with $100$ candidates at a single amplitude, after five rounds of $20$ all new-only rules have selected essentially the same training set. More generally, uncertainty-based selection often does not outperform well-tuned random selection on in-distribution test error~\citep{munjal2022robust,luth2023navigating}, in part because it favours atypical, hard-to-learn samples~\citep{karamcheti2021mind}. Its usual value is to find what the model has not seen, and the mixed-pool experiment above shows exactly that: $D_M$ selects new structures, whereas random selection spends labels on structures already in the training set.}

\begin{revblock}
\subsection{Reproducibility of the ranking across independently trained models}
\label{app:review-seeds}
The main analyses use one checkpoint per system. Table~\ref{tab:review-seeds} repeats them for the three independently trained models per PBE system used in Appendix~\ref{app:ensemble}, each evaluated with its own $D_M$ at $K=8$. The pooled Spearman correlation is $0.981$--$0.990$ for all nine models, and the within-level values for $\varsigma\le0.3$\,\AA\ and on the original test splits are similar across seeds. The low in-distribution value for bilayer graphene appears for all three seeds ($0.425$, $0.520$, $0.491$), so it reflects the narrow in-distribution error range of this system rather than a single checkpoint. At $\varsigma=1.0$\,\AA, where every prediction is already unusable, the within-level ordering does not reproduce ($-0.23$ to $0.50$).

\begin{table}[ht]
\centering
\caption{Spearman $r_s(D_M,\mathrm{MAE})$ for three independently trained models per system ($K=8$). Pooled: $90$ relabelled shifted structures; $\varsigma$ columns: $18$ structures per level; last column: original test split. Seed $0$ is the released checkpoint.}
\label{tab:review-seeds}
\small
\setlength{\tabcolsep}{4pt}
\begin{tabular}{lcccccccc}
\toprule
System & Seed & Pooled & $\varsigma=0$ & $0.03$ & $0.1$ & $0.3$ & $1.0$ & Test split \\
\midrule
Graphene & 0 & 0.988 & 0.85 & 0.75 & 0.66 & 0.78 & 0.50 & 0.902 \\
 & 1 & 0.986 & 0.95 & 0.73 & 0.86 & 0.74 & $-0.05$ & 0.912 \\
 & 2 & 0.990 & 0.91 & 0.78 & 0.88 & 0.78 & 0.43 & 0.927 \\
\midrule
MoS$_2$ & 0 & 0.988 & 0.91 & 0.94 & 0.77 & 0.65 & 0.25 & 0.705 \\
 & 1 & 0.983 & 0.68 & 0.90 & 0.75 & 0.68 & $-0.08$ & 0.773 \\
 & 2 & 0.989 & 0.88 & 0.96 & 0.79 & 0.59 & 0.45 & 0.653 \\
\midrule
Bilayer gr. (PBE) & 0 & 0.981 & 0.47 & 0.93 & 0.88 & 0.52 & $-0.23$ & 0.425 \\
 & 1 & 0.985 & 0.55 & 0.95 & 0.88 & 0.69 & 0.08 & 0.520 \\
 & 2 & 0.983 & 0.60 & 0.94 & 0.74 & 0.66 & $-0.13$ & 0.491 \\
\bottomrule
\end{tabular}
\end{table}
\end{revblock}

\subsection{Scope and limitations of the reliability analysis}

The experiments above establish that $D_M$ can rank large prediction errors under the tested structural shifts and can identify redundant candidates in a small mixed-pool acquisition problem. They do not establish that $D_M$ is a calibrated uncertainty estimate. In particular, it cannot detect bias or correlated error shared by all rollout steps.

The empirical scope is also limited. We do not compare with a learned heteroscedastic uncertainty model. The ensemble experiment contains only three members per PBE system, with unequal training budgets. The active-learning pilot uses one displacement amplitude, $100$ candidates, five greedy acquisition rounds, and no diversity term. It is therefore a feasibility study rather than a full evaluation within a large-scale active-learning workflow. Broader conclusions will require larger candidate pools, matched computational budgets, purpose-built uncertainty baselines, and multiple types of distribution shift. \FloatBarrier
\section{Additional prediction results}
\subsection{What changes when the number of inference steps increases?}
\label{app:depth}

Each evaluation of the vector field contains the same fixed-depth equivariant interaction network $\Phi_\theta$. Increasing $K$ does not change its parameters or the depth of an individual evaluation; it increases only the number of times the shared field is applied. At every rollout step, the structure-dependent node and edge features are initialized from the same cached embeddings $(\bm n^0,\bm e^0)$. Information from earlier evaluations is carried instead by the evolving node- and edge-resolved Hamiltonian iterate $\widetilde\Ham^{(k)}$. Thus, later evaluations process the same structure together with a state generated by the preceding steps. Changing $K$ affects both the Euler step size and the sequence of self-generated iterates at which the field is evaluated. These iterates need not coincide with the teacher states used during training. We therefore treat the fixed-checkpoint sweep in Table~\ref{tab:k-sweep} as an empirical accuracy--computation trade-off rather than as a formal numerical-convergence result.

\paragraph{Accuracy of the individual step estimates.}
Table~\ref{tab:per-step-members} resolves the $K=4$ rollout into its four normalized-target estimates. The first estimate is evaluated at $t_0=0$ and $\widetilde\Ham^{(0)}=0$, before the state contains information from an earlier evaluation. It has the largest error on all three PBE benchmarks. The remaining estimates consume self-generated Hamiltonian states and have substantially smaller, mutually similar errors. The terminal prediction is the average of these four estimates. Its MSE is $3\%$--$32\%$ lower than the mean MSE of an individual estimate and lies within $3\%$ of the best single estimate. It is $2.5\%$ better than the best single estimate on MoS$_2$ and only marginally worse on the two graphene datasets. This behavior is consistent with Proposition~\ref{prop:correlated-temporal-average}: averaging removes the non-common part of the stepwise errors but leaves their shared component.

\begin{table}[ht]
\caption{Per-step errors of the $K=4$ rollout. Each entry is the masked
MSE (meV$^2$) against the DFT target when a single step estimate $q_k$ is
used as the prediction; ``Terminal'' is the MSE of the average of the four
step estimates, i.e.\ of $\widetilde\Ham^{(4)}$. Test split, all frames, $K=4$,
PBE checkpoints of the $K$-sweep in Table~\ref{tab:k-sweep}.}
\label{tab:per-step-members}
\centering
\small
\setlength{\tabcolsep}{5pt}
\begin{tabular}{lccccc}
\toprule
System & Step 0 & Step 1 & Step 2 & Step 3 & Terminal \\
\midrule
Graphene              & 0.0414 & 0.0361 & 0.0361 & 0.0369 & 0.0362 \\
MoS$_2$               & 0.0279 & 0.0126 & 0.0113 & 0.0128 & 0.0110 \\
Bilayer graphene (PBE) & 0.1323 & 0.1240 & 0.1259 & 0.1291 & 0.1245 \\
\bottomrule
\end{tabular}
\end{table}

\subsection{Does the field use the structure or rescale its iterate?}
\label{app:structure-swap}

\paragraph{Potential shortcut.}
On the teacher path, $\widetilde\Ham_t=tQ(\mathcal S)$,
and therefore 
\begin{equation}
    Q(\mathcal S)=\frac{\widetilde\Ham_t}{t},
    \qquad t>0.
\end{equation}
A field could consequently fit the teacher velocity by dividing its state input by $t$, without using the structure. A related shortcut was identified by \citet{kim2024simulationfree} for simulation-free neural-ODE training on paired data. In our setting, the source state is fixed at zero and the structure is provided as a separate input. The relevant failure mode is therefore not collapse of a structure encoder, but a field that ignores $\mathcal S$ whenever $t>0$ and recovers the target only by rescaling $\widetilde\Ham_t$. 

An exact rescaler would also make the rollout independent of $K$. Let $q_0=\bm f_\theta(0,0;\mathcal S)$ be the first output. After the first Euler update, $\widetilde\Ham^{(1)}=\frac{q_0}{K}$. If every later evaluation returned $\widetilde\Ham^{(k)}/t_k$, then it would return $q_0$ at every step, and the terminal prediction would equal the $K=1$ prediction for every $K$. The substantial dependence on $K$ in Table~\ref{tab:k-sweep} therefore rules out this exact shortcut, although it does not exclude partial use of state rescaling.

Measurements made only on matched teacher pairs $\bigl(tQ(\mathcal S),\mathcal S\bigr)$ cannot distinguish the intended predictor from the shortcut: both return approximately $Q(\mathcal S)$ there. We therefore combine an analytic constraint near $t=0$ with an off-manifold structure-swap probe.

\paragraph{Constraint near the zero state.}
Assume that, for fixed $(t,\mathcal S)$, the trained field is locally Lipschitz in its Hamiltonian input on the segment between $0$ and $tQ(\mathcal S)$. Let $L_{t,\mathcal S}$ be a corresponding Lipschitz constant, and define the teacher-state residual $\epsilon_{t,\mathcal S}:=\|\bm f_\theta(tQ,t;\mathcal S)-Q(\mathcal S)\|_M$, and the triangle inequality then gives
\begin{equation}
    \label{eq:lip-state}
    \bigl\|\bm f_\theta(0,t;\mathcal S)-Q(\mathcal S)\bigr\|_M
    \;\leq\;\epsilon_{t,\mathcal S}+L_{t,\mathcal S}\,t\,\|Q(\mathcal S)\|_M .
\end{equation}
The left-hand side evaluates the field with no Hamiltonian information in its state input. If the teacher-state residual is small and $L_{t,\mathcal S}$ remains bounded as $t\rightarrow0$, Eq.~\eqref{eq:lip-state} forces the zero-state output to approach the structure-specific target. Near the source, the field must therefore obtain the target information from $\mathcal S$. By contrast, the exact map $\widetilde\Ham/t$ has state derivative proportional to $1/t$ and is singular at the source.

This argument is qualitative: we do not estimate a uniform Lipschitz constant, and the training objective controls an average residual rather than its supremum. It consequently rules out an exact bounded rescaler near $t=0$ but does not quantify how strongly the field uses the state at larger $t$. The following probe addresses that question empirically.

\paragraph{Structure-swap probe.}
For two test structures $\mathcal S$ and $\mathcal S^{\prime}$ from the same system, we hold the state fixed at the teacher state of $\mathcal S$ and change only the structure input. We compare $\bm f_\theta(t\,Q(\mathcal S),t;\mathcal S)$ and $\bm f_\theta(t\,Q(\mathcal S),t;\mathcal S^{\prime})$ through
\begin{equation}
    \varrho(t)=\frac{\bigl\|\bm f_\theta(t\,Q(\mathcal S),t;\mathcal S')-\bm f_\theta(t\,Q(\mathcal S),t;\mathcal S)\bigr\|_M}
{\bigl\|Q(\mathcal S')-Q(\mathcal S)\bigr\|_M}.
\end{equation}
A state-only rescaler is unaffected by the swap and gives $\varrho=0$. A field that ignores the state and predicts the corresponding target entirely from geometry gives $\varrho=1$, up to prediction error. We find that $\|\bm f_\theta(t\,Q(\mathcal S),t;\mathcal S)-Q(\mathcal S)\|_M$ is $0.0001$ in the units of Table~\ref{tab:structure-swap}; this sets the measurement floor.

\paragraph{Results.}
Table~\ref{tab:structure-swap} reports the probe for monolayer MoS$_2$, using the checkpoint of Table~\ref{tab:accuracy} and $40$ random test-structure pairs. Replacing only the structure input changes the field output by $78\%$--$95\%$ of the frame-to-frame target difference. The swapped output is between $2.7$ and $15$ times closer to $Q(\mathcal S^{\prime})$ than to $Q(\mathcal S)$. Thus, the geometry remains the dominant input throughout the tested range of $t$.

The influence of the injected state nevertheless increases with $t$. The sum of the distances from the swapped output to the two targets exceeds
$\left\|Q(\mathcal S')-Q(\mathcal S)\right\|_M$
by only $1.1\%$--$6.1\%$, indicating that the output remains close to the segment joining them. Projecting onto that segment as $(1-w)Q(\mathcal S)+wQ(\mathcal S^{\prime})$ places approximately $5\%$ of the weight on the state-associated target at $t=1/8$ and $23\%$ at $t=7/8$. This projection is only a geometric summary of the output; it should not be interpreted as an internal mixing mechanism.

Taken together, the $K$-dependence, the near-source constraint, and the swap probe reject the hypothesis that the trained field merely divides its state by $t$. The field continues to read the structure at every tested path coordinate while using the Hamiltonian iterate as supplementary information.

\begin{table}[ht]
\centering
\caption{Structure-swap probe on monolayer MoS$_2$, $40$ random test pairs.
$\varrho$ is the relative displacement of the velocity output when only the
structure input is replaced; $0$ corresponds to a pure rescaler and $1$ to a
state-independent field. The last two columns give the distance from the
swapped output to each target as an absolute masked norm; for reference the
frame-to-frame target spread is $\|Q(\mathcal S')-Q(\mathcal S)\|_M=0.0964$, so
the first of them approximately equals $\varrho$ once divided by it. The measurement floor is
$0.0001$, i.e.\ about $0.1\%$ of that spread.}
\label{tab:structure-swap}
\small
\begin{tabular}{lccc}
\toprule
$t$ & $\varrho$ & to $Q(\mathcal S)$ & to $Q(\mathcal S')$ \\
\midrule
$1/8$ & $0.949\pm0.002$ & 0.0915 & 0.0060 \\
$1/4$ & $0.908\pm0.004$ & 0.0875 & 0.0110 \\
$1/2$ & $0.844\pm0.007$ & 0.0813 & 0.0189 \\
$3/4$ & $0.796\pm0.009$ & 0.0767 & 0.0250 \\
$7/8$ & $0.777\pm0.010$ & 0.0748 & 0.0275 \\
\bottomrule
\end{tabular}
\end{table}

\paragraph{Probe scope.}
The probe uses a teacher state from $\mathcal S$, not a self-generated rollout state. When paired with $\mathcal S^{\prime}$, this input is deliberately off the teacher manifold; the experiment therefore tests the field's dependence on its two inputs rather than the distribution of states encountered during inference. Frames from the same system can also have slightly different edge lists. We inject the state only on the intersection of the two edge sets, which covers $98.8\%$ of Hamiltonian rows on average, and set the remaining near-cutoff rows to zero in both branches. The effect of this approximation is included in the $0.0001$ measurement floor reported above.

\FloatBarrier
\begin{revblock}
\section{Baselines, computational cost, and transfer to another backbone}
\label{app:review}

\subsection{Same-backbone direct predictor}
\label{app:review-direct}
To separate the effect of the rollout from that of the backbone, we train a direct predictor with the same $105.9$M-parameter network as the released monolayer-graphene model, without the time and Hamiltonian inputs, on the same data and split until the validation error plateaued. Table~\ref{tab:review-direct} compares it with HIVE. At equal latency (one field evaluation, $137$\,ms on one A100), HIVE with $K=1$ is more accurate than the direct predictor, and $K=8$ improves further. Together with the $K$ sweep (Table~\ref{tab:k-sweep}) and the latencies in Table~\ref{tab:review-cost}, this gives the accuracy--latency trade-off of HIVE. To check that the gain is not only a matter of size, we also train a smaller HIVE with the per-head width halved ($58.1$M parameters). It already beats the $105.9$M direct predictor at $K=1$ and reaches $0.0755$\,meV at $K=8$; its $D_M$ ranks the test errors as well as the released model's (Spearman $0.913$ vs $0.902$; $0.988$ for both over the $90$ relabelled shifted structures).

\begin{table}[ht]
\centering
\caption{Same-backbone direct predictor versus HIVE, monolayer graphene, test MAE (meV).}
\label{tab:review-direct}
\small
\begin{tabular}{lcccc}
\toprule
Model & Params & Inputs & Field evaluations & Test MAE \\
\midrule
Direct (same backbone) & 105.9M & geometry & 1 & 0.1081 \\
HIVE, $K=1$ & 105.9M & geometry, $t$, $H_t$ & 1 & 0.0815 \\
HIVE, $K=8$ & 105.9M & geometry, $t$, $H_t$ & 8 & 0.0665 \\
Smaller HIVE, $K=1$ & 58.1M & geometry, $t$, $H_t$ & 1 & 0.0978 \\
Smaller HIVE, $K=8$ & 58.1M & geometry, $t$, $H_t$ & 8 & 0.0755 \\
\bottomrule
\end{tabular}
\end{table}

\subsection{Memory and speed of four backbones}
\label{app:review-cost}
Table~\ref{tab:review-cost} and Fig.~\ref{fig:review-cost} report training and inference costs for our SO(2) backbone and three published Hamiltonian backbones at several widths, all measured under the same conditions: one A100-80GB GPU, monolayer graphene ($72$ atoms), batch size $1$, float32, median over the same $10$ test structures. Inference is one forward pass of each model; for HIVE we also report the $K=8$ rollout, in which the geometric embedding is computed once. Weights are random, since only timing is measured. Parameter count does not predict speed. Our SO(2) convolution has many parameters but is fast and light in memory, whereas Clebsch--Gordan tensor products (DeepH-E3, MACE-H) have few parameters but are slower. Gaunt products (Hot-Ham) are fastest at small width, but their training memory rises steeply with width and the $24\times$ variant does not fit on an 80\,GB GPU. A training step uses one field evaluation for every model; each released HIVE model was trained on a single GPU for about $2$ to $14$ GPU-days, depending on the system. On monolayer graphene a compact model such as Hot-Ham ($0.95$M parameters) is as accurate as HIVE and much faster ($47$\,ms vs $922$\,ms for $K=8$); our accuracy advantage is on MoS$_2$ and bilayer graphene, together with the error ranking that a direct predictor does not provide. Our backbone is aimed at the regime where capacity matters: equivariant models keep improving with model size on large datasets~\citep{uma,equiformerv2}, and the SO(2) convolution grows cheaply with parameters (training step $240\to380$\,ms from $7.4$M to $105.9$M), whereas Gaunt-product memory grows steeply.

\begin{table}[ht]
\centering
\caption{Cost on one A100-80GB, monolayer graphene ($72$ atoms), batch size $1$, float32, median over the same $10$ test structures. Op.: equivariant operation. Train step: forward and backward pass. Random weights (timing only).}
\label{tab:review-cost}
\small
\setlength{\tabcolsep}{3pt}
\begin{tabular}{llrcccc}
\toprule
Model & Op. & Params & \shortstack{Train mem\\(GiB)} & \shortstack{Train step\\(ms)} & \shortstack{Inference\\(ms)} & \shortstack{HIVE $K=8$\\(ms)} \\
\midrule
Ours, $C=32$ & SO(2) & 7.4M & 1.42 & 240 & 91 & 568 \\
Ours, $C=64$ & SO(2) & 27.3M & 2.58 & 251 & 96 & 613 \\
Ours, $C=96$ & SO(2) & 60.1M & 3.83 & 309 & 114 & 746 \\
Ours, $C=128$ (released) & SO(2) & 105.9M & 5.18 & 380 & 137 & 922 \\
Hot-Ham $1\times$ & Gaunt & 0.95M & 0.88 & 151 & 47 & -- \\
Hot-Ham $4\times$ & Gaunt & 13.5M & 4.77 & 260 & 69 & -- \\
Hot-Ham $8\times$ & Gaunt & 53.1M & 16.41 & 535 & 117 & -- \\
Hot-Ham $16\times$ & Gaunt & 210.5M & 60.57 & 1432 & 277 & -- \\
Hot-Ham $24\times$ & Gaunt & 472.3M & OOM & -- & -- & -- \\
DeepH-E3 $1\times$ & CG & 0.72M & 2.34 & 700 & 153 & -- \\
DeepH-E3 $8\times$ & CG & 28.2M & 13.37 & 957 & 258 & -- \\
DeepH-E3 $16\times$ & CG & 109.2M & 26.91 & 1680 & 420 & -- \\
MACE-H $1\times$ & CG & 2.42M & 11.59 & 833 & 220 & -- \\
MACE-H $4\times$ & CG & 17.3M & 25.39 & 1525 & 477 & -- \\
\bottomrule
\end{tabular}
\end{table}

\begin{figure}[ht]
\centering
\includegraphics[width=0.49\textwidth]{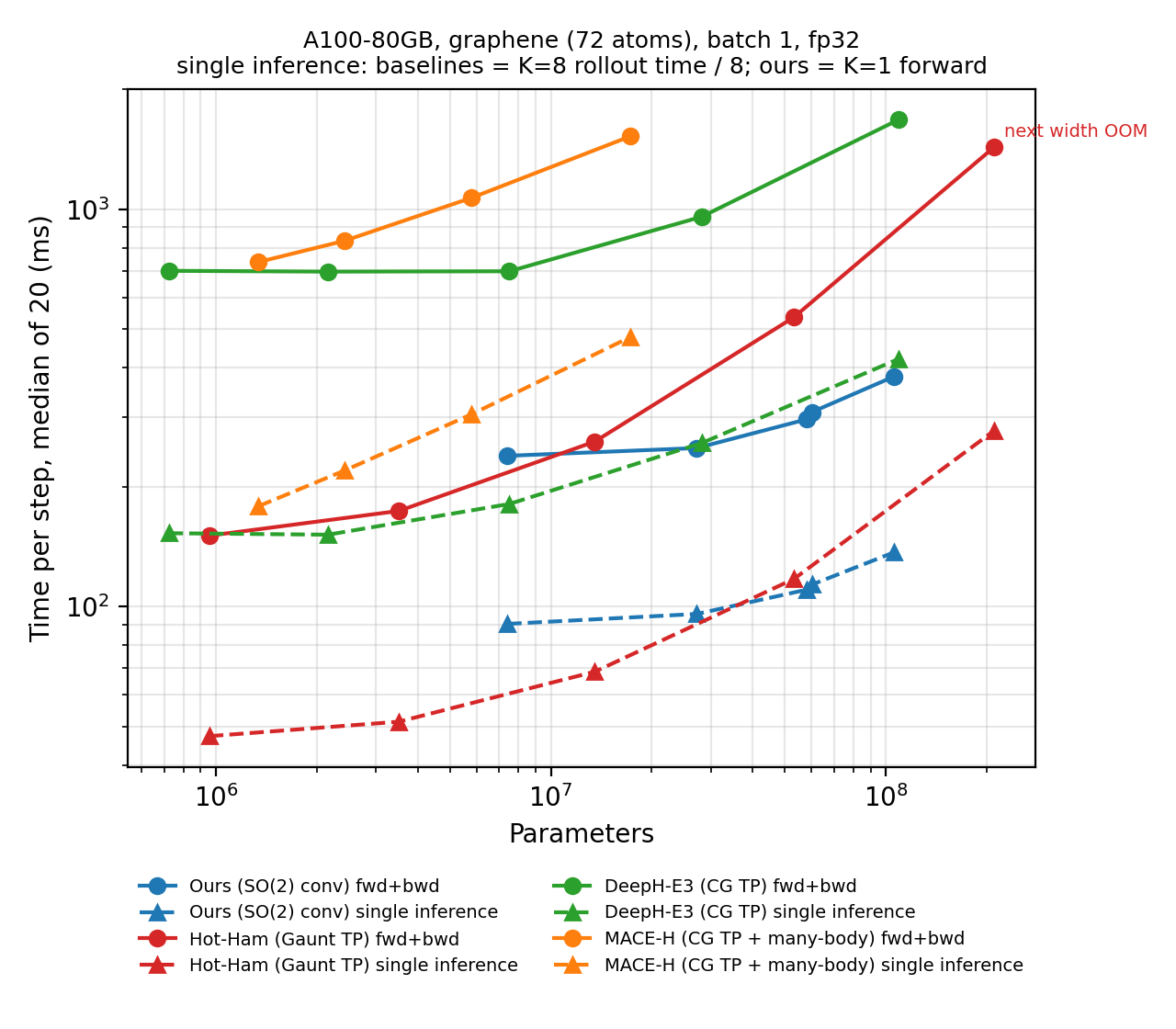}\hfill
\includegraphics[width=0.49\textwidth]{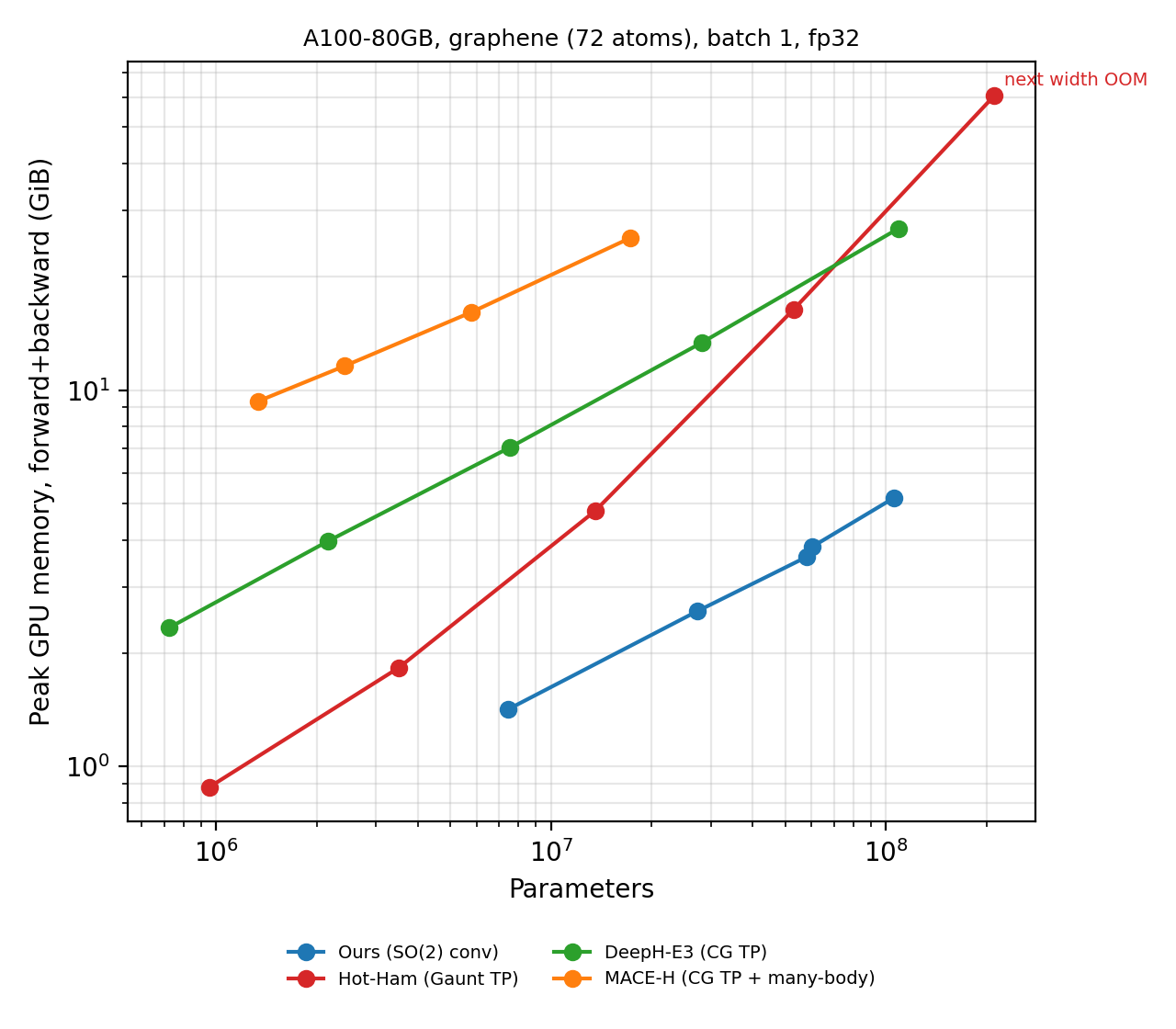}
\caption{Training-step and single-inference time (left) and peak memory (right) against parameter count for the four backbones (data of Table~\ref{tab:review-cost}).}
\label{fig:review-cost}
\end{figure}

\paragraph{Geometry caching.}
The geometry-only part of the released model (edge geometry, radial basis, edge rotations and Wigner matrices, and the initial node and edge embeddings) is computed once per structure and reused by every step. On one A100 it costs $24$\,ms. Each step (lifting $H_t$ and embedding $t$, two backbone layers, decoding, and the Euler update) costs $113$\,ms, of which the backbone accounts for $86$\,ms. The geometry part is therefore $18\%$ of the $K=1$ time ($137$\,ms) and $3\%$ of the $K=8$ time ($922$\,ms, compared with about $1095$\,ms if it were recomputed at every step). Graph construction on the CPU adds $29$\,ms once and is not included in these times.

\subsection{Contribution of the time and Hamiltonian inputs}
\label{app:review-ablation}
We train three variants with the same backbone at reduced width ($C=32$) and identical settings on monolayer graphene: geometry only, geometry and time, and geometry, time, and $H_t$ (full HIVE). The checkpoints in Table~\ref{tab:review-ablation} are intermediate, taken during training before the learning-rate schedule had finished, so the accuracy comparison may still change; the full variant converges more slowly and was still improving. The three variants currently have test MAE of the same order. The clear difference is in error ranking. Without $H_t$, the stepwise estimates hardly change ($D_M\approx0.004$\,meV for every structure), and $D_M$ ranks errors poorly; the geometry-only model has zero dispersion by construction. With $H_t$, $D_M$ ranks the test errors with Spearman correlation $0.96$, and it is also more informative within each displacement level up to $0.3$\,\AA.

\begin{table}[ht]
\centering
\caption{Input ablation at $C=32$, monolayer graphene, intermediate checkpoints (training in progress). Test MAE in meV; $r_s$ is the Spearman correlation between $D_M$ ($K=8$) and per-structure MAE on the test split and within each displacement level of the relabelled shifted structures ($18$ per level).}
\label{tab:review-ablation}
\small
\setlength{\tabcolsep}{4pt}
\begin{tabular}{lccccccccc}
\toprule
Inputs & MAE $K=1$ & MAE $K=8$ & $r_s$ test & pooled & $\varsigma=0$ & $0.03$ & $0.1$ & $0.3$ & $1.0$ \\
\midrule
geometry & 0.145 & 0.145 & -- & -- & -- & -- & -- & -- & -- \\
geometry, $t$ & 0.140 & 0.140 & 0.530 & 0.976 & 0.62 & $-0.27$ & 0.50 & 0.73 & 0.43 \\
geometry, $t$, $H_t$ & 0.236 & 0.185 & 0.961 & 0.988 & 0.96 & 0.69 & 0.78 & 0.75 & 0.35 \\
\bottomrule
\end{tabular}
\end{table}

\subsection{HIVE on another backbone: DeepH-E3}
\label{app:review-deephe3}
To test whether the shared-weight rollout transfers to a different network, we apply HIVE to DeepH-E3~\citep{deephe3_2023}, a Clebsch--Gordan tensor-product model, and train it with and without HIVE using the same code, data, and schedule on monolayer graphene. The HIVE variant adds the time embedding and the lifted state $H_t$ as inputs and is trained with the same objective and rollout as our model; the direct variant is the original network. Both variants follow the same step learning-rate schedule (halved every $300$ epochs after epoch $700$). Table~\ref{tab:review-deephe3} compares the best validation MAE within each learning-rate stage. With HIVE, DeepH-E3 is lower at every stage, by $2.5\%$--$7\%$ (one seed), and the same model also ranks its own errors: the Spearman correlation between $D_M$ and per-structure test MAE is $0.939$, with test MAE $0.338$\,meV.

\begin{table}[ht]
\centering
\caption{DeepH-E3 with and without HIVE, monolayer graphene, same code, data, and learning-rate schedule. Best validation MAE (meV, over all directed edges) within each learning-rate stage; the HIVE run had not finished the $3.75\times10^{-4}$ stage at the time of writing.}
\label{tab:review-deephe3}
\small
\begin{tabular}{lcccc}
\toprule
Learning rate & Epochs & Direct & + HIVE & Reduction \\
\midrule
$3.0\times10^{-3}$ & 0--700 & 0.539 & 0.514 & 4.6\% \\
$1.5\times10^{-3}$ & 701--1000 & 0.439 & 0.408 & 7.1\% \\
$7.5\times10^{-4}$ & 1001--1300 & 0.363 & 0.354 & 2.5\% \\
$3.75\times10^{-4}$ & 1301--1600 & 0.339 & 0.327 & 3.5\% \\
\bottomrule
\end{tabular}
\end{table}

\subsection{Context: DFT cost and large systems}
\label{app:review-dft}
Kohn--Sham DFT is the workhorse of electronic-structure calculation: it was recognized by the 1998 Nobel Prize in Chemistry~\citep{nobel1998chemistry}, several DFT papers are among the most cited in all of science~\citep{vannoorden2014top100}, and it is used routinely to predict material properties in academia and industry~\citep{jones2015,hafner2006toward}. Its bottleneck is the self-consistent solution for the Hamiltonian, whose cost grows cubically with the number of atoms $N$ because of repeated diagonalization. A model that predicts $H$ directly replaces this step; band structures and densities of states then follow from one diagonalization~\citep{deeph_2022}. That diagonalization retains its own cost, which becomes the bottleneck for very large systems~\citep{deephe3_2023}.

HIVE still requires DFT labels and is trained per system. It replaces the self-consistent step for structures near the training data, and $D_M$ indicates which structures should be sent back to DFT. Like DeepH and DeepH-E3, HIVE is a message-passing network with a finite cutoff, so generating $H$ costs $O(N)$. We measured its cost.

Table~\ref{tab:review-supercell} and Fig.~\ref{fig:review-supercell} tile one real $72$-atom graphene test structure into $n\times n$ supercells and time the released model on one A100 (float32). Time grows linearly with $N$ (log--log slope $0.96$ up to $4{,}608$ atoms), and one 80\,GB GPU fits about $7{,}000$ atoms. For the same structures we run OpenMX self-consistent calculations with the settings of the released dataset on $36$ CPU cores (one MPI process per core, AMD EPYC~9825). The comparison is therefore between one A100 and $36$ CPU cores. The $k$-point mesh is reduced as the cell grows ($5\times5$, $3\times3$, $2\times2$, $2\times2$, and $1\times1$, i.e.\ $25$, $9$, $4$, $4$, and $1$ $k$-points), which is why the OpenMX time grows less steeply between $1{,}152$ and $2{,}592$ atoms. HIVE with $K=8$ is two to three orders of magnitude faster than OpenMX at the sizes where both were run.

\begin{table}[ht]
\centering
\caption{Inference cost against system size (released HIVE, tiled real $72$-atom graphene test structure, one A100-80GB, float32) and OpenMX self-consistent time for the same structures on $36$ CPU cores, with the number of $k$-points.}
\label{tab:review-supercell}
\small
\setlength{\tabcolsep}{4pt}
\begin{tabular}{rrccccc}
\toprule
Atoms & Edges & One field eval.\ (s) & $K=8$ (s) & Peak mem.\ $K=8$ (GiB) & OpenMX (s) & $k$-points \\
\midrule
72 & 2{,}808 & 0.135 & 0.92 & 1.17 & 33.8 & 25 \\
288 & 11{,}232 & 0.311 & 2.25 & 3.46 & 324 & 9 \\
648 & 25{,}272 & 0.604 & 4.46 & 7.24 & 1{,}568 & 4 \\
1{,}152 & 44{,}928 & 1.02 & 7.56 & 12.55 & 7{,}568 & 4 \\
2{,}592 & 101{,}088 & 2.22 & 16.5 & 27.73 & 9{,}513 & 1 \\
4{,}608 & 179{,}712 & 3.93 & 29.4 & 48.98 & not run$^{*}$ & 1 \\
\bottomrule
\multicolumn{7}{l}{\footnotesize $^{*}$Requires about 1.1\,TB of memory.}
\end{tabular}
\end{table}

\begin{figure}[ht]
\centering
\includegraphics[width=0.49\textwidth]{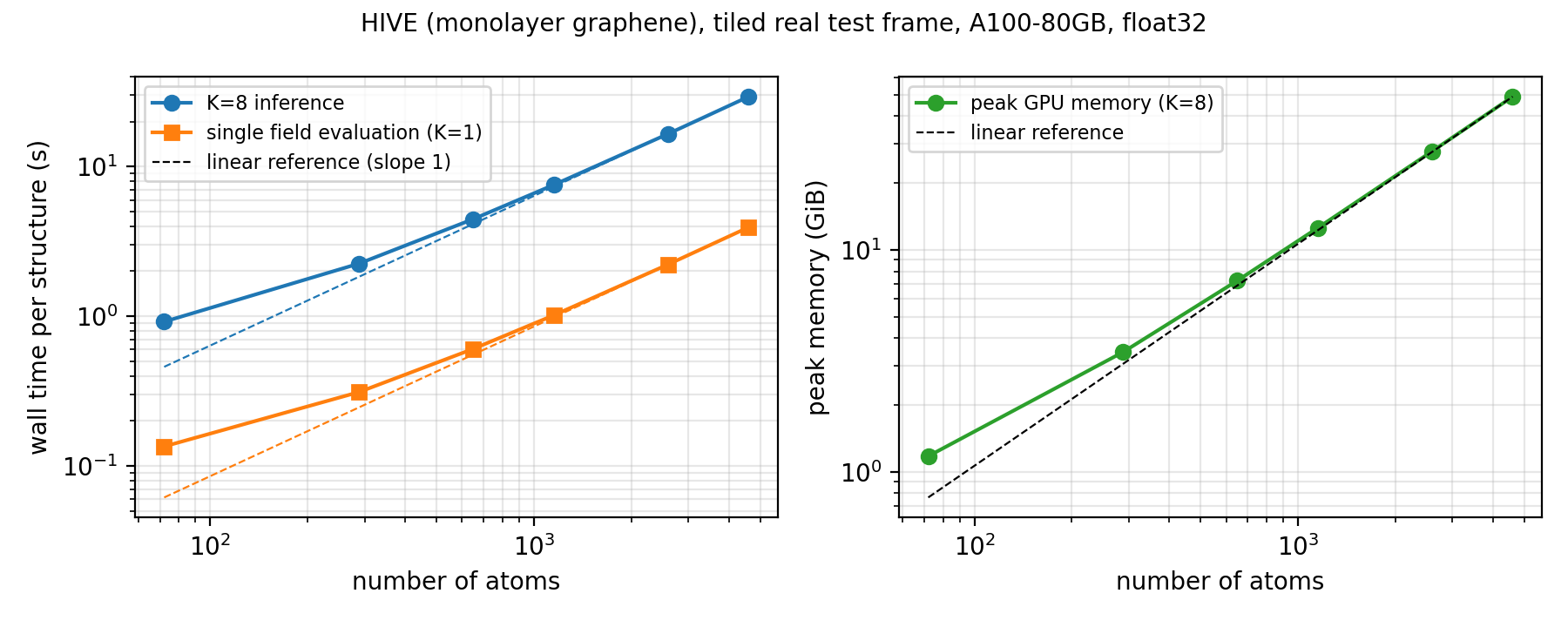}\hfill
\includegraphics[width=0.49\textwidth]{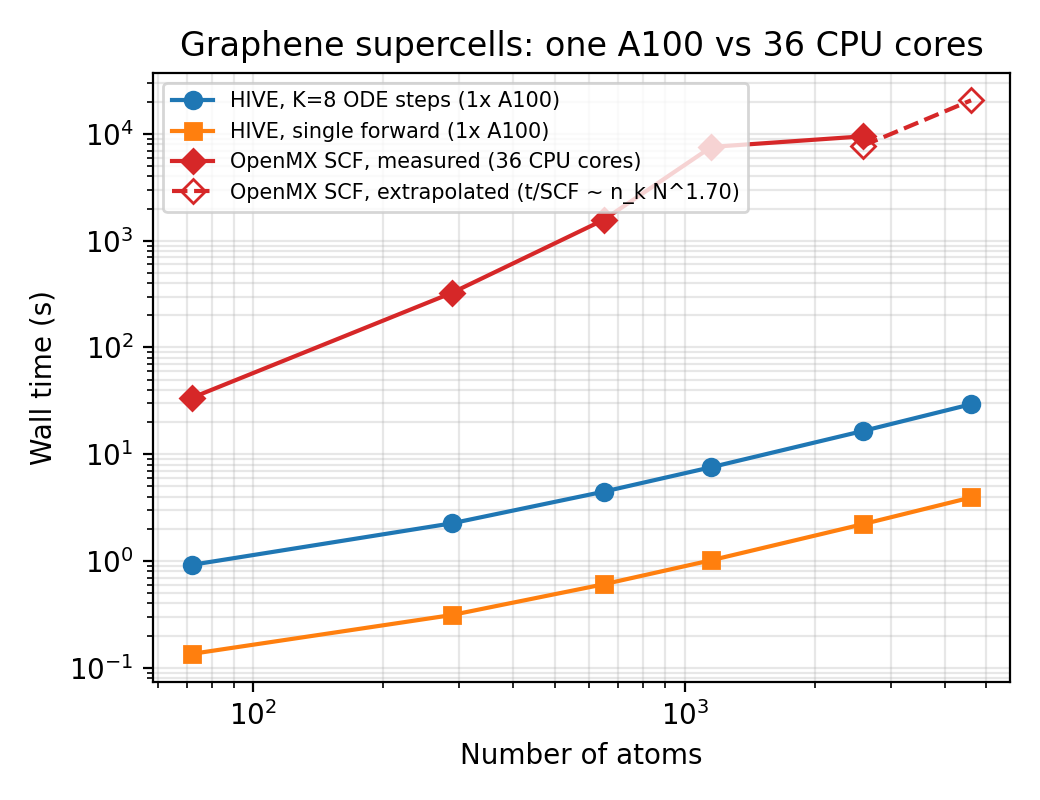}
\caption{Left: HIVE inference time and peak memory against the number of atoms (log--log; dashed: slope $1$). Right: HIVE on one A100 against OpenMX self-consistent calculations on $36$ CPU cores for the same supercells (data of Table~\ref{tab:review-supercell}); open symbols are extrapolations, not measurements.}
\label{fig:review-supercell}
\end{figure}
\end{revblock}
\FloatBarrier

\end{document}